\documentclass[10pt,journal,letterpaper]{IEEEtran}
\usepackage{amsmath,amssymb,amsthm,bm}
\usepackage{graphicx,booktabs,tabularx}
\usepackage{microtype}
\usepackage{cite}
\usepackage{xr-hyper}
\usepackage[hidelinks]{hyperref}
\newcommand{\OFDMexternaldocument}[1]{%
  \externaldocument{xref-build/#1}[#1.pdf]%
}
\newtheorem{theorem}{Theorem}
\newtheorem{proposition}{Proposition}
\newtheorem{lemma}{Lemma}
\newtheorem{remark}{Remark}
\DeclareMathOperator{\diag}{diag}
\DeclareMathOperator{\tr}{tr}

\hypersetup{pdfauthor={Changheng Li and Sen Yuan}}

\OFDMexternaldocument{supplement}
\hypersetup{pdftitle={Optimality and Robustness of OFDM for Aperiodic Ranging Under Unequal Symbol Fourth Moments}}
\begin{document}
\title{Optimality and Robustness of OFDM for Aperiodic\\Ranging Under Unequal Symbol Fourth Moments}
\author{Changheng Li and Sen Yuan\thanks{C. Li and S. Yuan are with the Faculty of Electrical Engineering, Mathematics and Computer Science, Delft University of Technology, Delft, The Netherlands.}}
\markboth{Manuscript, December 2026}{Li and Yuan: Optimality and Robustness of OFDM for Aperiodic Ranging}
\maketitle
\begin{abstract}
In integrated sensing and communication, orthogonal frequency-division multiplexing (OFDM) is known to minimize average aperiodic ranging sidelobes when symbols share identical fourth moments below two. Yet practical payloads under mixed constellations or subcarrier-dependent probabilistic shaping often have unequal fourth moments, even at equal average symbol power. This paper answers two fundamental questions for finite-block aperiodic ranging: when does OFDM remain optimal, and how much does it lose otherwise? To this end, we minimize the expected weighted aperiodic integrated sidelobe level (EISL) over unitary modulation bases for independent, zero-mean, proper complex unit-power symbols with fourth moments below two. First, for block length $N\ge 3$ and nonnegative lag weights with nonincreasing weight-to-lag ratios, we prove that OFDM is globally optimal if and only if all fourth moments coincide or the weights are linear in lag. Next, for nonlinear weights, we show that OFDM's loss grows quadratically with small fourth-moment mismatch, while under nonincreasing weights any basis matching or outperforming OFDM deviates from uniform entrywise power at most linearly in this mismatch. Furthermore, closed-form bounds certify that OFDM's unweighted full-lag relative EISL loss stays below $3.48\%$ for any mixture of quadrature phase-shift keying and 64-ary quadrature amplitude modulation ($3.25\%$ under equal counts), while first-lag loss vanishes as $O(1/N)$ under fixed heterogeneous mixtures. Finally, we combine a convex doubly stochastic relaxation with multi-start unitary optimization to bracket the finite-block loss across mixed constellations. Numerical results further show that localized lag-prefix redesign consistently inflates out-of-window sidelobes, worsening full-lag EISL and confirming OFDM's robustness.
\end{abstract}


\section{Introduction}
\label{sec:introduction}
Communication-centric integrated sensing and communication (ISAC) reuses standardized communication waveforms for radar sensing with low implementation complexity~\cite{ref1,ref2,ref3,ref8}. In monostatic or cooperative bi-static setups, the sensing receiver knows the transmitted waveform and can exploit both pilot and data symbols for matched-filter ranging~\cite{ref3,ref8}. Because data symbols are random, however, matched-filter sidelobes fluctuate across blocks, and strong reflectors can mask weaker echoes. This reflects the deterministic-random tradeoff in ISAC~\cite{ref3,ref20}. While a sufficiently long cyclic prefix (CP) yields periodic autocorrelation, sensing beyond the CP or with CP-free finite-block frames relies on linear matched filtering and is governed by the aperiodic autocorrelation~\cite{ref8,ref10}. In this regime, the expected weighted integrated sidelobe level (EISL) measures average sidelobe leakage across random payloads~\cite{ref8,ref10}.

In orthogonal communication systems, this sidelobe behavior depends jointly on the signaling basis and the payload symbol statistics~\cite{ref8}. Specifically, standard orthogonal waveforms modulate random symbols onto a unitary basis, such as the identity matrix for single-carrier transmission, the normalized inverse discrete Fourier transform (IDFT) matrix for orthogonal frequency-division multiplexing (OFDM), or Hadamard and delay-Doppler transforms~\cite{ref8,ref9}. For independent unit-power symbols, every unitary basis preserves transmit energy, white covariance, and mutual information over additive white Gaussian noise (AWGN) channels~\cite{ref8}. Because squared autocorrelation magnitudes are quartic in the transmitted samples, however, the choice of basis still affects the EISL through the symbol fourth moments~\cite{ref8,ref9}. When all symbols share the same sub-Gaussian fourth moment (below two), as in a single quadrature amplitude modulation (QAM) or phase-shift keying (PSK) constellation, OFDM globally minimizes periodic sidelobes at every lag~\cite{ref8} as well as weighted aperiodic sidelobes under any nonincreasing lag weights, including uniform full-lag and near-mainlobe window weights~\cite{ref10}.

In practical multicarrier transceivers, however, symbols within a block rarely share a single fourth moment, even at equal average power. Unequal fourth moments arise in adaptive bit loading~\cite{ref4,ref5}, OFDM-ISAC constellation selection~\cite{ref6}, and subcarrier-dependent probabilistic shaping~\cite{ref7}. Under periodic autocorrelation, OFDM's global optimality extends directly to unequal fourth moments below two~\cite{ref8}. For finite-block aperiodic ranging, by contrast, existing optimality guarantees assume identical fourth moments~\cite{ref10}, leaving the heterogeneous case open. Against this background, two questions arise: \emph{Under unequal symbol fourth moments, when does OFDM remain globally optimal for finite-block aperiodic ranging, and how much performance does it lose otherwise?}

\subsection{Related Work}
Existing theory has established OFDM optimality for random ISAC ranging under identical symbol fourth moments below two. Liu \emph{et al.} proved global OFDM optimality for periodic sidelobes and local optimality for unweighted full aperiodic sidelobes~\cite{ref8}, and extended periodic optimality to Nyquist pulse-shaped signaling~\cite{ref9}. In the periodic case, Fourier columns individually attain the per-column bound, so unequal fourth moments still preserve optimality. Xiong \emph{et al.}~\cite{ref10} proved global OFDM optimality for every equal-weight aperiodic prefix (which extends by nonnegative combinations to all nonincreasing lag weights), identified the frequency-shifted Fourier family as the exact minimizer set, and characterized single-lag optima. Because the proof in~\cite{ref10} sums all columns with equal weight so that unitarity acts globally, unequal fourth moments break this unweighted-sum structure. Analyzing unequal fourth moments instead requires a column-wise diagonal majorant that bounds each column individually while preserving row-norm coupling across columns.

Fixing the symbol distributions separates unitary basis selection from complementary ISAC approaches. These include constellation and shaping design~\cite{ref6,ref7,ref11}, power and resource allocation~\cite{ref12,ref23}, deterministic sequence design~\cite{ref13,ref14}, precoding and waveform shaping~\cite{ref15,ref16,ref17,ref18,ref19,ref22}, fundamental tradeoff and ambiguity analyses~\cite{ref20,ref21}, and constellation-independent receivers~\cite{ref24}.

\subsection{Contributions}
Our main contributions build on a sharp column-wise diagonal majorant that upper-bounds each column's weighted aperiodic autocorrelation energy by a weighted sum of its sample powers:
\begin{enumerate}
\item \emph{Exact optimality classification (Proposition~\ref{prop:majorant}, Theorem~\ref{thm:classification}).} On the cone of nonnegative lag weights with nonincreasing lag-normalized ratios ($N\ge 3$), OFDM is globally optimal if and only if all fourth moments coincide or the weights are linear in lag. Whenever optimality holds, the frequency-shifted Fourier family $\mathcal F_N$ is the exact minimizer set; otherwise, no Fourier basis is first-order stationary, and an explicit commutator direction yields strict ascent.
\item \emph{Quadratic sensitivity and power stability (Theorem~\ref{thm:quadratic}).} Retaining the full majorant quadratic form separates fourth-moment heterogeneity from lag-weight sensitivity. This proves quadratic loss scaling whenever lag weights are nonlinear and linear entrywise power stability under a strict curvature condition satisfied by all nontrivial nonincreasing weights.
\item \emph{Nonasymptotic bounds and numerical evaluation (Proposition~\ref{prop:ds_bounds}, Section~\ref{sec:numerics}).} Doubly stochastic power constraints yield closed-form prefix upper bounds—including a dimension-free all-lag ceiling and $O(1/N)$ first-lag decay—along with a convex quadratic relaxation. Multi-start unitary optimization benchmarks these bounds across mixed constellations and shows that localized prefix redesign consistently inflates out-of-window sidelobes enough to worsen full-lag sidelobe energy.
\end{enumerate}

Section~\ref{sec:model} formulates the model, Sections~\ref{sec:global}--\ref{sec:loss} develop the optimality classification and loss bounds, and Sections~\ref{sec:numerics}--\ref{sec:conclusion} present numerical results and conclusions. Supporting lemmas (Lemmas~\ref{lem:cumulative}--\ref{lem:coercivity}) are proved in the Appendix. The Supplementary Material provides prefix-bound derivations (Section~\ref{app:prefix}) along with optimization methodology and perturbation-scaling plots (Section~\ref{supp:numerics}).

\section{System Model and Problem Formulation}\label{sec:model}
This section formalizes the finite-block aperiodic sidelobe metric, the heterogeneous fourth-moment symbol model, and the resulting unitary optimization problem. Let $\mathcal{U}(N)=\{U\in\mathbb C^{N\times N}:U^HU=I_N\}$ be the $N\times N$ unitary group, with time samples indexed by $i=0,\ldots,N-1$ and symbols by $j=1,\ldots,N$. Throughout, $\mathrm i=\sqrt{-1}$, while $\overline{(\cdot)}$, $(\cdot)^T$, $(\cdot)^H$, and $(\cdot)^\dagger$ denote complex conjugation, transpose, conjugate transpose, and the Moore--Penrose pseudoinverse. We write $\mathbf1$ and $\mathbf1_{\{\cdot\}}$ for the all-ones vector and indicator function, $\mathbf1^\perp=\{d\in\mathbb R^N:\mathbf1^Td=0\}$, $|\cdot|^{\circ 2}$ for entrywise squared modulus, and $\|\cdot\|_2$, $\|\cdot\|_F$, and $\|\cdot\|_{\mathrm{op}}$ for the Euclidean, Frobenius, and spectral norms.

\subsection{Weighted Aperiodic Sidelobe Energy}
For a finite-duration block $x=(x_0,\ldots,x_{N-1})^T\in\mathbb C^N$, extended by zero outside $\{0,\ldots,N-1\}$, the deterministic aperiodic autocorrelation at lag $k$ is
\begin{equation}
 r_k(x)=\sum_{i=0}^{N-k-1}\overline{x_i}x_{i+k},
 \qquad 0\leq k<N,
 \label{eq:autocorrelation}
\end{equation}
with $r_{-k}(x)=\overline{r_k(x)}$ and $r_k(x)=0$ for $|k|\geq N$. For a zero-Doppler point target with complex reflectivity $\chi$ and integer delay $\tau_0$, matched filtering the received echo $y_n=\chi x_{n-\tau_0}+\nu_n$ (in additive noise $\nu_n$) against $x$ yields $\sum_n\overline{x_n}y_{n+\tau}=\chi r_{\tau-\tau_0}(x)+\xi(\tau)$, where $\xi(\tau)=\sum_n\overline{x_n}\nu_{n+\tau}$. Thus $|r_k(x)|^2$ measures self-clutter leakage at relative delay $k=\tau-\tau_0$. Given nonnegative lag weights $a=(a_1,\ldots,a_{N-1})^T\in\mathbb R_{\ge 0}^{N-1}\setminus\{0\}$, the weighted positive-lag sidelobe energy is
\begin{equation}
 S_{a}(x)=\sum_{k=1}^{N-1}a_k|r_k(x)|^2.
 \label{eq:weighted-energy}
\end{equation}

\subsection{Symbol Statistics and Unitary Modulation}
The payload $s=(s_1,\ldots,s_N)^T$ consists of independent, zero-mean, proper complex random variables satisfying
\begin{equation}
 \mathbb E s_j=\mathbb E s_j^2=0,\quad
 \mathbb E|s_j|^2=1,\quad
 \mu_{4,j}:=\mathbb E|s_j|^4<2,
 \label{eq:symbols}
\end{equation}
for $j=1,\ldots,N$, as satisfied by standard unit-power $M$-PSK ($M\ge 4$) and square QAM alphabets. By Jensen's inequality, every unit-power symbol distribution satisfies $\mu_{4,j}=\mathbb E|s_j|^4\ge(\mathbb E|s_j|^2)^2=1$. Transmitting $x=Us$ via a payload-independent unitary basis $U=[u_1,\ldots,u_N]\in\mathcal U(N)$ preserves $\|Us\|_2^2=\|s\|_2^2$ and $\mathbb E[Us(Us)^H]=I_N$. Define the kurtosis deficits
\begin{equation}
 \kappa_j=2-\mu_{4,j},\qquad 0<\kappa_j\leq1,
 \label{eq:kappa}
\end{equation}
and $\kappa=(\kappa_1,\ldots,\kappa_N)^T$. Unit-power uniform quadrature PSK (QPSK), 16-QAM, 64-QAM, and 256-QAM have $\mu_4=1$, $33/25$, $29/21$, and $593/425$, corresponding to $\kappa=1$, $17/25$, $13/21$, and $257/425$, respectively.

Let $J_k\in\{0,1\}^{N\times N}$ be the $k$-th superdiagonal shift matrix with ones at $(i,i+k)$ ($0\le i<N-k$), so $r_k(x)=x^HJ_kx$. Extending~\cite{ref8} to unequal fourth moments via independence and~\eqref{eq:symbols}, we obtain for any $M\in\mathbb C^{N\times N}$
\begin{equation}
 \mathbb E|s^HMs|^2
 =|\operatorname{tr}M|^2+\|M\|_F^2
 -\sum_{j=1}^{N}\kappa_j|M_{jj}|^2.
 \label{eq:fourth-moment}
\end{equation}

\subsection{EISL Objective and the Fourier Family}
Applying~\eqref{eq:fourth-moment} to $M=U^HJ_kU$ (where $M_{jj}=u_j^HJ_ku_j=r_k(u_j)$, $\operatorname{tr}M=0$, and $\|M\|_F^2=N-k$) and summing over $k=1,\ldots,N-1$ with weights $a_k$ gives the weighted EISL:
\begin{equation}
 \operatorname{EISL}_{a,\kappa}(U)
 :=\mathbb E S_{a}(Us)
 =C_{a}-J_{a,\kappa}(U),
 \label{eq:eisl}
\end{equation}
with basis-independent constant $C_a=\sum_{k=1}^{N-1}a_k(N-k)$ and deterministic score $J_{a,\kappa}(U)=\sum_{j=1}^{N}\kappa_j S_{a}(u_j)$. Minimizing $\operatorname{EISL}_{a,\kappa}(U)$ over $\mathcal U(N)$ is thus equivalent to
\begin{equation}
 \max_{U\in\mathcal U(N)} J_{a,\kappa}(U).
 \label{eq:optimization}
\end{equation}

Standard OFDM employs the normalized IDFT matrix $V=[v_1,\ldots,v_N]$ with $V_{ij}=N^{-1/2}e^{\mathrm{i}2\pi i(j-1)/N}$, whose columns satisfy $|r_k(v_j)|=(N-k)/N$ and $S_a(v_j)=q_a$, giving
\begin{equation}
 q_{a}=\frac1{N^2}\sum_{k=1}^{N-1}a_k(N-k)^2,\qquad
 J_{a,\kappa}(V)=q_{a}\sum_{j=1}^{N}\kappa_j.
 \label{eq:fourier-value}
\end{equation}
For any permutation matrix $\Pi$, diagonal unitary matrix $\Lambda$, and $D_N(\theta)=\operatorname{diag}(1,e^{\mathrm{i}\theta},\ldots,e^{\mathrm{i}(N-1)\theta})$, define the \emph{frequency-shifted Fourier family}
\begin{equation}
 \mathcal F_N=\{D_N(\theta)V\Pi\Lambda:\theta\in\mathbb R,\ \Pi,\ \Lambda\}.
 \label{eq:fourier-family}
\end{equation}
Every $U\in\mathcal F_N$ satisfies $|r_k(u_j)|=(N-k)/N$ and achieves~\eqref{eq:fourier-value}. Section~\ref{sec:global} determines when bases in $\mathcal F_N$ remain globally optimal once the fourth moments differ.
\section{Global Optimality of Fourier Modulation}
\label{sec:global}

This section classifies exactly when OFDM remains globally optimal under unequal symbol fourth moments. We first state the classification on a broad lag-weight cone, then construct a sharp column-wise diagonal majorant, and finally prove both global sufficiency and commutator nonstationarity.

\subsection{Exact Optimality Classification}
Consider the convex cone of lag-weight profiles whose lag-normalized ratios are nonincreasing:
\begin{equation}
 \mathcal{A}_{N}
 =\left\{a\in\mathbb R_{\ge 0}^{N-1}:
 a_1\ge\frac{a_2}{2}\ge\cdots\ge\frac{a_{N-1}}{N-1}\right\}.
 \label{eq:cone}
\end{equation}
This cone contains all nonincreasing weights as well as sublinearly or linearly increasing weights such as $a_k=k^\alpha$ for $0<\alpha\le 1$.

\begin{theorem}[Global optimality of Fourier modulation]\label{thm:classification}
Let $N\ge3$, $a\in\mathcal A_N\setminus\{0\}$, and $\kappa_j>0$ for all $j=1,\ldots,N$. A basis in $\mathcal F_N$ solves~\eqref{eq:optimization} (equivalently, globally minimizes $\operatorname{EISL}_{a,\kappa}$ over $\mathcal U(N)$) if and only if
\begin{equation}
 \kappa_1=\cdots=\kappa_N
 \quad\text{or}\quad
 a_k=ck\ (1\le k<N),\quad c>0.
 \label{eq:classification}
\end{equation}
Whenever~\eqref{eq:classification} holds, the set of all global maximizers in $\mathcal U(N)$ is $\mathcal F_N$. Whenever~\eqref{eq:classification} fails, no member of $\mathcal F_N$ is first-order stationary on $\mathcal U(N)$. In the linear-weight case $a_k=ck$, the global minimum EISL is
\begin{equation}
 \min_{U\in\mathcal U(N)}\operatorname{EISL}_{a,\kappa}(U)
 =\frac{c(N^2-1)}{12}\sum_{j=1}^N\mu_{4,j}.
 \label{eq:linear_minimum}
\end{equation}
\end{theorem}

For instance, for any prefix $a_k=\mathbf1_{\{k\le K\}}$, OFDM is globally optimal if and only if all symbol fourth moments coincide. (At $N=2$, $a_1$ is trivially linear.)

\begin{remark}[Scope of the weight cone $\mathcal A_N$]\label{rem:cone_boundary}
Practical ranging typically emphasizes near-mainlobe lags via prefixes or nonincreasing weights, whereas $a_k=ck$ is an extreme ray of $\mathcal A_N$ on which each Fourier column is individually optimal (as shown below). Conversely, $\mathcal A_N$ does not exhaust all weights under which OFDM is optimal for equal $\kappa_j$: single-lag weights $a_k=\mathbf1_{\{k=m\}}$ ($1<m<N$) lie outside $\mathcal A_N$, yet~\cite{ref10} shows that OFDM remains optimal if and only if $m\mid N$.
\end{remark}

\subsection{A Sharp Diagonal Majorant}
For $N=3$ and lag $1$, a Fourier column $v=(1,1,1)^T/\sqrt3$ gives $|r_1(v)|^2=4/9$, whereas $z=(1/2,1/\sqrt2,1/2)^T$ concentrates power at the center sample to reach $|r_1(z)|^2=1/2>4/9$. OFDM optimality therefore cannot be proved by bounding $S_a(u_j)\le q_a$ column by column. To exploit unitary row coupling $\sum_{j=1}^N|U_{ij}|^2=1$, we majorize $S_a(z)$ by a weighted sum of $|z_i|^2$ with shared weights $w_i$.

\begin{proposition}[Sharp diagonal majorant]\label{prop:majorant}
For every $N\ge 2$, $a\in\mathcal A_N\setminus\{0\}$, and $z\in\mathbb C^N$,
\begin{equation}
 S_{a}(z)\le \|z\|_2^2\sum_{i=0}^{N-1}w_i|z_i|^2,
 \label{eq:majorant}
\end{equation}
where $w=(w_0,\ldots,w_{N-1})^T$ is given by
\begin{equation}
 w_i=\frac1N\sum_{k=1}^{N-1}a_k(N-k)
 \bigl(\mathbf1_{\{i\ge k\}}+\mathbf1_{\{i+k<N\}}\bigr)-q_{a}.
 \label{eq:w}
\end{equation}
For $z\ne 0$, equality holds in~\eqref{eq:majorant} if and only if $z$ is a constant-modulus sinusoid:
\begin{equation}
 z_i=c_0e^{\mathrm i\theta i},\qquad c_0\ne 0,\quad \theta\in\mathbb R.
 \label{eq:majorant_equality}
\end{equation}
Moreover, $\sum_{i=0}^{N-1}w_i=Nq_a$, and $w$ is the unique real vector of minimum trace $\sum_i w_i$ for which~\eqref{eq:majorant} holds for all $z\in\mathbb C^N$.
\end{proposition}

\begin{figure}[t]
\centering
\includegraphics[width=0.94\columnwidth]{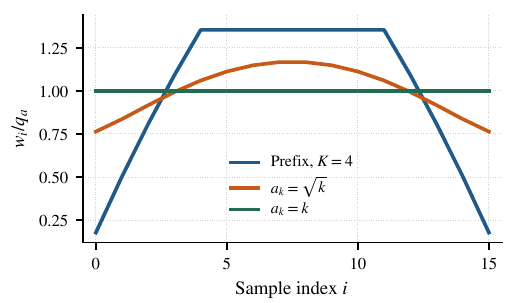}
\caption{Normalized majorant coefficients $w_i/q_a$ from~\eqref{eq:w} for $N=16$ under three profiles in $\mathcal A_N$. Linear weights $a_k=k$ yield a flat profile ($w_i\equiv q_a$), whereas other profiles weight interior samples strictly above endpoints.}
\label{fig:majorant}
\end{figure}

\begin{proof}
We establish~\eqref{eq:majorant}--\eqref{eq:majorant_equality} in three steps, with the supporting sum-of-squares lemmas proved in the Appendix.

\emph{Step 1: construction of~\eqref{eq:w}.}
Any $\tilde w$ satisfying~\eqref{eq:majorant} on $z_i=\sqrt{p_i}$ over the simplex $\{p\ge 0:\mathbf1^Tp=1\}$ must obey $\tilde w^Tp\ge f_a(p):=S_a(\sqrt{p_0},\ldots,\sqrt{p_{N-1}})$. At $\bar p=\mathbf1/N$, we have $\sum_i\tilde w_i=N\tilde w^T\bar p\ge Nf_a(\bar p)=Nq_a$. If any $\tilde w$ attains this lower bound, $\tilde w^Tp$ must be tangent to $f_a$ at the interior point $\bar p$, which means $\tilde w=\nabla f_a(\bar p)+\lambda\mathbf1$. Direct differentiation gives
 $[\nabla f_a(\bar p)]_i=\frac1N\sum_{k=1}^{N-1} a_k(N-k)
 \bigl(\mathbf1_{\{i\ge k\}}+\mathbf1_{\{i+k<N\}}\bigr)$.
Differentiating $f_a(t\bar p)=t^2f_a(\bar p)$ ($t>0$) at $t=1$ gives $\bar p^T\nabla f_a(\bar p)=2f_a(\bar p)=2q_a$. Enforcing $\tilde w^T\bar p=q_a$ fixes $\lambda=-q_a$, yielding $\tilde w=w$ in~\eqref{eq:w}.

\emph{Step 2: Proof of~\eqref{eq:majorant}.}
For $z\in\mathbb C^N$, set $p_i=|z_i|^2$, $\rho=\|z\|_2^2$, and $d=p-\rho\bar p$ ($\mathbf1^Td=0$). Expanding $|r_k(z)|^2$ and combining two square completions of its cross terms with weights $\vartheta_{ij}=(j-i)/N\in(0,1)$ and $1-\vartheta_{ij}$ (see the Appendix) yields $|r_k(z)|^2=P_k(p)-R_k(z)$, separating the nonnegative phase-mismatch residual
\begin{align}
 R_k(z)={}&\sum_{0\le i<j<N-k}\Bigl\{
 \vartheta_{ij}|\overline z_i z_j-\overline z_{i+k}z_{j+k}|^2\notag\\
 &\qquad+(1-\vartheta_{ij})|z_i z_{j+k}-z_{i+k}z_j|^2\Bigr\}
 \label{eq:residual}
\end{align}
from the power quadratic form
\begin{multline}
 P_k(p)=\left(\sum_{i=0}^{N-k-1}p_i\right)
             \left(\sum_{i=0}^{N-k-1}p_{i+k}\right)\\
 +\frac1N\sum_{0\le i<j<N-k}(j-i)
             (p_i-p_{i+k})(p_j-p_{j+k}).
 \label{eq:power_polynomial}
\end{multline}
Write $P_a(p)=\sum_{k=1}^{N-1}a_kP_k(p)$, so $S_a(z)=P_a(p)-\sum_{k=1}^{N-1}a_kR_k(z)$ and, for $z_i=\sqrt{p_i}$ ($p\in\mathbb R_{>0}^N$), $f_a(p)=P_a(p)-\sum_{k=1}^{N-1}a_kR_k(\sqrt p)$. At $\bar p$, every difference inside the squares of $R_k(\sqrt p)$ vanishes, so both $R_k(\sqrt p)$ and its gradient vanish there; hence $P_a(\bar p)=q_a$ and $\nabla P_a(\bar p)=w+q_a\mathbf1$. Because $P_a$ is a quadratic form, its expansion at $p=\rho\bar p+d$ (with $\mathbf1^Td=0$ and $w^T\bar p=q_a$) gives $P_a(p)=\rho^2P_a(\bar p)+\rho\nabla P_a(\bar p)^Td+P_a(d)=\rho^2q_a+\rho w^Td+P_a(d)=\rho w^Tp+P_a(d)$. Combining this with $S_a(z)=P_a(p)-\sum_{k=1}^{N-1}a_kR_k(z)$ yields
\begin{equation}
 \rho w^Tp-S_a(z)
 =\sum_{k=1}^{N-1} a_kR_k(z)-\sum_{k=1}^{N-1} a_kP_k(d).
 \label{eq:gap_centered}
\end{equation}
Since $R_k(z)\ge 0$, it suffices to show $-\sum_{k=1}^{N-1}a_kP_k(d)\ge 0$. Setting $b_k=a_k/k$ ($1\le k<N$) and $b_N=0$, every $a\in\mathcal A_N$ decomposes into truncated linear ramps as $a_k=\sum_{K=1}^{N-1}(b_K-b_{K+1})k\mathbf1_{\{k\le K\}}$.
In the Appendix, Lemmas~\ref{lem:cumulative}--\ref{lem:gram} express $-N\sum_{k=1}^K kP_k(d)$ as a sum of squares via cumulative coordinates and reflection symmetry, establishing $-\sum_{k=1}^{N-1}a_kP_k(d)\ge 0$ and hence~\eqref{eq:majorant}.

\emph{Step 3: Equality and uniqueness.}
Since $a\in\mathcal A_N\setminus\{0\}$ implies $a_1>0$, equality in~\eqref{eq:majorant} requires $R_1(z)=0$ by~\eqref{eq:gap_centered}. For $N\ge 3$, the $(i,j)=(t-1,t)$ terms in $R_1(z)$ enforce $\overline z_{t-1}z_t=\overline z_tz_{t+1}$ and $z_{t-1}z_{t+1}=z_t^2$ ($1\le t\le N-2$). If some interior entry $z_t\ne 0$, taking moduli gives $|z_{t-1}|=|z_t|=|z_{t+1}|>0$ and hence $z_{t+1}/z_t=z_t/z_{t-1}=e^{\mathrm i\theta}$; propagating outward yields~\eqref{eq:majorant_equality}. If instead $z_1=\cdots=z_{N-2}=0$, the $(i,j)=(0,N-2)$ term in $R_1(z)$ forces $z_0z_{N-1}=0$; since $z\ne 0$, only one endpoint is nonzero, which cannot attain equality because $S_a(z)=0$ while $w_0=w_{N-1}=N^{-2}\sum_{k=1}^{N-1}a_kk(N-k)>0$. For $N=2$,~\eqref{eq:majorant} reduces to $a_1|z_0z_1|^2\le \frac{a_1}{4}\|z\|_2^4$, with equality if and only if $|z_0|=|z_1|$. Conversely, direct substitution confirms equality on~\eqref{eq:majorant_equality}.
\end{proof}

Fig.~\ref{fig:majorant} plots the normalized majorant coefficients $w_i/q_a$. Whenever $a\in\mathcal A_N\setminus\{0\}$ is not proportional to $k$, $w_i$ is symmetric and weights interior samples strictly above the endpoints (proved in~\eqref{eq:w_endpoints}). For $a_k=k$, reindexing $k\mapsto N-k$ in~\eqref{eq:w} gives $w_i\equiv(N^2-1)/12$, reducing~\eqref{eq:majorant} to $\sum_{k=1}^{N-1}k|r_k(z)|^2\le\frac{N^2-1}{12}\|z\|_2^4$ and making each Fourier column individually optimal on the unit sphere.

\subsection{Proof of Theorem~\ref{thm:classification}}
We now combine the diagonal majorant of Proposition~\ref{prop:majorant} with a first-order unitary variation to establish Theorem~\ref{thm:classification}.

\begin{proof}[Proof of Theorem~\ref{thm:classification}]
Write $J=J_{a,\kappa}$, $D_\kappa=\diag(\kappa)$, and $W=\diag(w)$. Summing Proposition~\ref{prop:majorant} weighted by $\kappa_j>0$ over the columns of $U\in\mathcal U(N)$ (using $\sum_j\kappa_j|U_{ij}|^2=[UD_\kappa U^H]_{ii}$) yields
\begin{equation}
 J(U)\le Q(U):=\tr(WUD_\kappa U^H),\qquad Q(V)=J(V).
 \label{eq:trace_majorant}
\end{equation}

\emph{Sufficiency and characterization of maximizers.}
If $\kappa=\kappa_0\mathbf1$, unitarity gives $UD_\kappa U^H=\kappa_0 I_N$, so $Q(U)=\kappa_0\tr W$ is constant on $\mathcal U(N)$ (row-norm cancellation). If $a_k=ck$, then $W=\gamma I_N$ with $\gamma=c(N^2-1)/12$, so $Q(U)=\gamma\tr D_\kappa$ is constant (per-column optimality). Since $Q(V)=J(V)$, every $U\in\mathcal F_N$ is globally optimal in both regimes. Any global maximizer $U$ obeys $Q(U)=J(U)$; since $\kappa_j>0$, every column attains equality in~\eqref{eq:majorant} and thus satisfies $U_{ij}=N^{-1/2}e^{\mathrm{i}(i\theta_j+\phi_j)}$. Orthogonality forces $\{\theta_j\}$ onto a shifted $2\pi/N$ grid modulo $2\pi$, i.e., $U\in\mathcal F_N$. For $a_k=ck$, $C_a=2N\gamma$ gives $C_a-\gamma\sum_j\kappa_j=\gamma\sum_j\mu_{4,j}$, proving~\eqref{eq:linear_minimum}.

\emph{Necessity and commutator nonstationarity.}
Suppose neither condition in~\eqref{eq:classification} holds, so $\kappa$ and $b_k=a_k/k$ are nonconstant. Define
\begin{equation}
 A=VD_\kappa V^H,\qquad X=[W,A]=WA-AW.
 \label{eq:commutator}
\end{equation}
For any skew-Hermitian $H$, the nonnegative gap $Q(e^{tH}V)-J(e^{tH}V)\ge 0$ attains its global minimum $0$ at $t=0$, so its first derivative vanishes at $t=0$ and $J$ and $Q$ share the same first variation at $V$:
\begin{equation}
 \left.\frac{d}{dt}J(e^{tH}V)\right|_{t=0}
 =\left.\frac{d}{dt}Q(e^{tH}V)\right|_{t=0}
 =-\tr([W,A]H).
 \label{eq:first_variation}
\end{equation}
Setting $H=X$ (satisfying $X^H=-X$) gives
\begin{equation}
 \left.\frac{d}{dt}J(e^{tX}V)\right|_{t=0}=\|X\|_F^2.
 \label{eq:ascent}
\end{equation}
Taking consecutive differences in~\eqref{eq:w}—where stepping from $r-1$ to $r$ unlocks the leftward lag-$r$ pair while losing the rightward lag-$(N-r)$ pair—yields
\begin{equation}
 w_r-w_{r-1}=\frac{r(N-r)}{N}(b_r-b_{N-r}),\qquad 1\le r<N.
 \label{eq:w_differences}
\end{equation}
Since $b_1\ge\cdots\ge b_{N-1}$ with $b_1>b_{N-1}$, $w$ is symmetric ($w_i=w_{N-1-i}$), nondecreasing toward the center, and strictly minimal at endpoints:
\begin{equation}
 w_0=w_{N-1}<w_i,\qquad 1\le i\le N-2.
 \label{eq:w_endpoints}
\end{equation}
Thus $w$ has no nontrivial cyclic period $m\in\{1,\ldots,N-1\}$ modulo $N$: if $w_{i-m}=w_i$ for all $i$, setting $i=m$ forces $m=N-1$ by~\eqref{eq:w_endpoints}, implying $w_1=w_0$ (at $i=0$), a contradiction for $N\ge 3$. Meanwhile, $A$ is circulant with entries determined by the discrete Fourier transform (DFT) coefficients of $\kappa$:
\begin{equation}
 A_{i\ell}=c_{i-\ell},\qquad
 c_m=\frac1N\sum_{j=1}^N \kappa_j e^{2\pi\mathrm{i}m(j-1)/N},
 \label{eq:moment_fourier}
\end{equation}
modulo $N$. Nonconstancy of $\kappa$ yields $c_m\ne 0$ for some $1\le m<N$, so $X_{i,i-m}=(w_i-w_{i-m})c_m$ cannot vanish for all $i$; hence $X\ne 0$ and~\eqref{eq:ascent} is strictly positive. For any $U_0=D_N(\theta)V\Pi\Lambda\in\mathcal F_N$, $D_{\widetilde\kappa}=\Pi D_\kappa\Pi^H$ remains nonconstant and $[W,U_0D_\kappa U_0^H]=D_N(\theta)[W,VD_{\widetilde\kappa}V^H]D_N(\theta)^H\ne 0$, proving nonstationarity on all of $\mathcal F_N$.
\end{proof}

Theorem~\ref{thm:classification} settles strict OFDM optimality on $\mathcal A_N$, but leaves open how large OFDM's loss becomes once fourth moments differ. Section~\ref{sec:loss} quantifies this loss by combining the majorant slack with unitary entrywise power constraints.

\section{Quantitative Robustness and Global Loss Bounds}
\label{sec:loss}

Whenever $a\in\mathcal A_N\setminus\{0\}$ is nonlinear and symbol fourth moments differ, no Fourier basis is first-order stationary. We now show why OFDM's global optimality loss nonetheless scales quadratically with small mismatch across all of $\mathcal A_N$, and derive closed-form and convex global upper bounds valid across arbitrary block lengths $N$.

\subsection{Gain--Penalty Decomposition and Full Quadratic Form}
Fix $N\ge 3$, $a\in\mathcal A_N\setminus\{0\}$, and $\kappa\in\mathbb R_{>0}^N$, with $w$ from~\eqref{eq:w} and $w^\circ=w-q_a\mathbf1$. The algebraic bounds below hold for any positive $\kappa$, while the physical unit-power range $\kappa\in(0,1]^N$ ensures $\operatorname{EISL}_{a,\kappa}(V)>0$ when normalizing relative loss. Define the global OFDM optimality gap and relative loss
\begin{equation}
 \begin{aligned}
  R_a(\kappa)&=\max_{U\in\mathcal U(N)}J_{a,\kappa}(U)-J_{a,\kappa}(V),\\
  \mathcal L_a(\kappa)&=\frac{R_a(\kappa)}{\operatorname{EISL}_{a,\kappa}(V)},
 \end{aligned}
 \label{eq:gap_def}
\end{equation}
the arithmetic mean $\bar\kappa=\frac1N\sum_j\kappa_j$, harmonic mean $\kappa_H=(\frac1N\sum_j\kappa_j^{-1})^{-1}$, centered mismatch $\varepsilon=\kappa-\bar\kappa\mathbf1=-(\mu_4-\bar\mu_4\mathbf1)$ (with $\mu_4=(\mu_{4,1},\ldots,\mu_{4,N})^T$ and $\bar\mu_4=\frac1N\sum_j\mu_{4,j}$), and entrywise power matrix $P(U)_{ij}=|U_{ij}|^2$. Writing $\zeta_j=P(U)_{:,j}-\mathbf1/N\in\mathbb R^N$, unitarity enforces
\begin{equation}
 \mathbf1^T\zeta_j=0\ (1\le j\le N),\qquad
 \sum_{j=1}^N\zeta_j=0,\qquad
 P(U)\in\mathcal B_N,
 \label{eq:ds_constraints}
\end{equation}
where $\mathcal B_N=\{P\in\mathbb R_{\ge 0}^{N\times N}:P\mathbf1=\mathbf1,\,\mathbf1^TP=\mathbf1\}$ is the Birkhoff polytope of doubly stochastic matrices.

Let $B_a\in\mathbb R^{N\times N}$ be the unique symmetric matrix satisfying $B_a\mathbf1=0$ and $d^TB_ad=-\sum_{k=1}^{N-1}a_kP_k(d)$ on $\mathbf1^\perp$ with $P_k$ in~\eqref{eq:power_polynomial}; Proposition~\ref{prop:majorant} ensures $B_a\succeq 0$. For any $z\in\mathbb C^N$ with $\zeta=|z|^{\circ 2}-\|z\|_2^2\mathbf1/N$,~\eqref{eq:gap_centered} expresses the column majorant slack as
\begin{align}
 \Delta_a(z)&=\|z\|_2^2 w^T|z|^{\circ 2}-S_a(z)\notag\\
 &=\sum_{k=1}^{N-1}a_kR_k(z)+\zeta^TB_a\zeta\ge \zeta^TB_a\zeta.
 \label{eq:slack}
\end{align}
Since $\mathbf1^T\zeta_j=0$ gives $w^TP(U)_{:,j}=q_a+(w^\circ)^T\zeta_j$ and $\sum_j\zeta_j=0$ cancels $\bar\kappa\sum_j(w^\circ)^T\zeta_j$, substituting $S_a(u_j)=q_a+(w^\circ)^T\zeta_j-\Delta_a(u_j)$ into $J_{a,\kappa}(U)-J_{a,\kappa}(V)$ yields the \emph{gain--penalty identity}:
\begin{equation}
 J_{a,\kappa}(U)-J_{a,\kappa}(V)=
 \underbrace{\sum_{j=1}^N\varepsilon_j(w^\circ)^T\zeta_j}_{\text{alignment gain}}
 -\underbrace{\sum_{j=1}^N\kappa_j\Delta_a(u_j)}_{\text{majorant slack penalty}}.
 \label{eq:gain_penalty}
\end{equation}
Dropping $\sum_k a_kR_k(u_j)\ge 0$ yields the concave quadratic majorant
\begin{equation}
 J_{a,\kappa}(U)-J_{a,\kappa}(V)
 \le\sum_{j=1}^N\Bigl[\varepsilon_j(w^\circ)^T\zeta_j-\kappa_j\zeta_j^TB_a\zeta_j\Bigr].
 \label{eq:quad_majorant}
\end{equation}

\subsection{Factorized Quadratic Loss and Power Stability on \texorpdfstring{$\mathcal A_N$}{AN}}
Maximizing~\eqref{eq:quad_majorant} directly over the affine constraints $\mathbf1^T\zeta_j=0$ and $\sum_j\zeta_j=0$ preserves both the full curvature matrix $B_a$ and row-sum coupling across columns. In the Appendix, Lemma~\ref{lem:coercivity} establishes two key structural properties of $B_a$ directly from Lemmas~\ref{lem:ramp}--\ref{lem:gram}. First, $w^\circ\in\operatorname{range}(B_a)$ for every $a\in\mathcal A_N\setminus\{0\}$. Second, $B_a|_{\mathbf1^\perp}$ is strictly positive definite (coercive, $\beta_a:=\lambda_{\min}(B_a|_{\mathbf1^\perp})>0$) if and only if $b_1>b_{\lfloor N/2\rfloor+1}$ with $b_k=a_k/k$, which holds for every nonzero nonincreasing weight vector and every $a_k=k^\alpha$ ($0<\alpha<1$). With $X=[W,VD_\kappa V^H]$, $\kappa_{\min}=\min_j\kappa_j$, $\kappa_{\max}=\max_j\kappa_j$, and $\|a\|_1=\sum_{k=1}^{N-1}a_k$, set
\begin{align}
 \Gamma&=\|X\|_F^2,\qquad L_a=\|a\|_1\kappa_{\max}(12+4\sqrt N),\notag\\
 \omega_a&=\min_{1\le m<N}\sum_{i=0}^{N-1}(w_i-w_{i-m})^2,
 \label{eq:gamma}
\end{align}
with indices modulo $N$ ($\omega_a>0$ whenever $a_k\not\propto k$ by~\eqref{eq:w_endpoints}).

\begin{theorem}[Factorized quadratic loss and entrywise power stability on $\mathcal A_N$]\label{thm:quadratic}
Let $N\ge3$, $a\in\mathcal A_N\setminus\{0\}$, and $\kappa_j>0$ ($j=1,\ldots,N$).
\begin{enumerate}
\item \emph{Factorized quadratic upper bound:} The global optimality gap obeys
\begin{align}
 R_a(\kappa)&\le U_a^{\mathrm{quad}}(\kappa)
 :=\frac{N(\bar\kappa-\kappa_H)}{4}\,(w^\circ)^TB_a^\dagger w^\circ\notag\\
 &\le\frac{(w^\circ)^TB_a^\dagger w^\circ}{4\kappa_{\min}}\|\varepsilon\|_2^2.
 \label{eq:full_quad_ub}
\end{align}
\item \emph{Geodesic correction and lower bound:} The explicit correction $U_{\mathrm{corr}}=e^{X/L_a}V$ achieves $J_{a,\kappa}(U_{\mathrm{corr}})-J_{a,\kappa}(V)\ge\Gamma/(2L_a)$, giving
\begin{equation}
 \frac{\omega_a}{2NL_a}\|\varepsilon\|_2^2
 \le R_a(\kappa)
 \le U_a^{\mathrm{quad}}(\kappa).
 \label{eq:loss_bounds}
\end{equation}
For fixed $N$ and nonlinear $a\in\mathcal A_N$, along $\kappa=\kappa_0\mathbf1+\delta g$ ($\kappa_0>0$, $\mathbf1^Tg=0$, $g\ne 0$) we have $R_a(\kappa)=\Theta(\|\varepsilon\|_2^2)=\Theta(\delta^2)$ as $\delta\to 0$; for physically realizable unit-power symbols, $0<\kappa_0<1$.
\item \emph{Entrywise power stability:} Every $U\in\mathcal U(N)$ with $J_{a,\kappa}(U)\ge J_{a,\kappa}(V)$ satisfies
\begin{equation}
 \sum_{j=1}^N\kappa_j\zeta_j^TB_a\zeta_j
 \le N(\bar\kappa-\kappa_H)\,(w^\circ)^TB_a^\dagger w^\circ.
 \label{eq:energy_stability}
\end{equation}
Whenever $\beta_a>0$ (including all nonzero nonincreasing weights and $a_k=k^\alpha$, $0<\alpha<1$), this yields
\begin{align}
 \left\|P(U)-\frac{\mathbf1\mathbf1^T}{N}\right\|_F
 &\le\sqrt{\frac{N(\bar\kappa-\kappa_H)}{\kappa_{\min}\beta_a}\,(w^\circ)^TB_a^\dagger w^\circ}\notag\\
 &\le\frac{\|w^\circ\|_2}{\kappa_{\min}\beta_a}\|\varepsilon\|_2.
 \label{eq:power_stability}
\end{align}
\end{enumerate}
\end{theorem}

\begin{proof}
\emph{Upper bound and power stability.}
By Lemma~\ref{lem:coercivity}, $w^\circ=B_a v^\star$ for $v^\star:=B_a^\dagger w^\circ\in\mathbf1^\perp$. Using $\sum_j\zeta_j=0$, we replace $\varepsilon_j=\kappa_j-\bar\kappa$ in~\eqref{eq:quad_majorant} by $\kappa_j-\kappa_H$, the unique Lagrange-multiplier shift for $\sum_j\zeta_j=0$ making the column maximizers $\zeta_j^\star=\frac{\kappa_j-\kappa_H}{2\kappa_j}v^\star$ sum to zero. Completing the square in the $B_a$-seminorm via $(v^\star)^TB_a=(w^\circ)^T$ and $(v^\star)^TB_av^\star=(w^\circ)^TB_a^\dagger w^\circ$ gives
\begin{align}
 &\sum_{j=1}^N\Bigl[(\kappa_j-\kappa_H)(w^\circ)^T\zeta_j-\kappa_j\zeta_j^TB_a\zeta_j\Bigr]\notag\\
 &=\sum_{j=1}^N\frac{(\kappa_j-\kappa_H)^2}{4\kappa_j}(w^\circ)^TB_a^\dagger w^\circ\notag\\
 &\quad-\sum_{j=1}^N\kappa_j\Bigl(\zeta_j-\frac{\kappa_j-\kappa_H}{2\kappa_j}v^\star\Bigr)^{\!T}\!B_a\Bigl(\zeta_j-\frac{\kappa_j-\kappa_H}{2\kappa_j}v^\star\Bigr).
 \label{eq:complete_sq_B}
\end{align}
Direct expansion gives
\begin{equation}
 \sum_{j=1}^N\frac{(\kappa_j-\kappa_H)^2}{\kappa_j}
 =\sum_{j=1}^N\Bigl(\kappa_j-2\kappa_H+\frac{\kappa_H^2}{\kappa_j}\Bigr)
 =N(\bar\kappa-\kappa_H),
 \label{eq:am_hm}
\end{equation}
and because $\kappa_H$ minimizes $c\mapsto\sum_j(\kappa_j-c)^2/\kappa_j$, we have $N(\bar\kappa-\kappa_H)\le\sum_j(\kappa_j-\bar\kappa)^2/\kappa_j\le\|\varepsilon\|_2^2/\kappa_{\min}$. Dropping the nonpositive second sum in~\eqref{eq:complete_sq_B} proves~\eqref{eq:full_quad_ub}.

When $J_{a,\kappa}(U)\ge J_{a,\kappa}(V)$,~\eqref{eq:quad_majorant} and $w^\circ=B_av^\star$ give $E:=\sum_j\kappa_j\zeta_j^TB_a\zeta_j\le\sum_j\kappa_j\bigl(\frac{\kappa_j-\kappa_H}{\kappa_j}v^\star\bigr)^TB_a\zeta_j$. Cauchy--Schwarz in the positive semidefinite form $\sum_j\kappa_j\langle\cdot,B_a\cdot\rangle$ yields
\begin{equation*}
 E\le\Bigl(\sum_{j=1}^N\frac{(\kappa_j-\kappa_H)^2}{\kappa_j}(w^\circ)^TB_a^\dagger w^\circ\Bigr)^{\!1/2}E^{1/2},
\end{equation*}
which implies~\eqref{eq:energy_stability} via~\eqref{eq:am_hm}. Under $\beta_a>0$, using $\kappa_j\zeta_j^TB_a\zeta_j\ge\kappa_{\min}\beta_a\|\zeta_j\|_2^2$ and $(w^\circ)^TB_a^\dagger w^\circ\le\|w^\circ\|_2^2/\beta_a$ gives~\eqref{eq:power_stability}.

\emph{Lower bound.}
Along $U(t)=e^{tX}V=[u_1(t),\ldots,u_N(t)]$, let $r_{k,j}(t)=u_j(t)^HJ_ku_j(t)$ and $f(t):=J_{a,\kappa}(e^{tX}V)=\sum_{j=1}^N\kappa_j\sum_{k=1}^{N-1}a_k|r_{k,j}(t)|^2$. By~\eqref{eq:ascent}, $f'(0)=\Gamma$. Since $X^H=-X$, each orthonormal column $u_j(t)$ obeys $u_j'=Xu_j$ and $u_j''=X^2u_j$. Using $\|J_k\|_{\mathrm{op}}\le 1$ in $r_{k,j}'=(u_j')^HJ_ku_j+u_j^HJ_ku_j'$ and $r_{k,j}''=(u_j'')^HJ_ku_j+2(u_j')^HJ_ku_j'+u_j^HJ_ku_j''$ gives $|r_{k,j}|\le 1$, $|r_{k,j}'|\le 2\|Xu_j\|_2$, and $|r_{k,j}''|\le 2\|Xu_j\|_2^2+2\|X^2u_j\|_2$, so $\frac{d^2}{dt^2}|r_{k,j}|^2=2|r_{k,j}'|^2+2\operatorname{Re}(\overline{r_{k,j}}r_{k,j}'')$ obeys $|\frac{d^2}{dt^2}|r_{k,j}(t)|^2|\le 12\|Xu_j\|_2^2+4\|X^2u_j\|_2$. Orthonormality of $\{u_j(t)\}$ gives $\sum_j\|Xu_j\|_2^2=\|X\|_F^2$ and $\sum_j\|X^2u_j\|_2\le\sqrt N\|X^2\|_F\le\sqrt N\|X\|_F^2$, whence $|f''(t)|\le L_a\Gamma$ for all $t\in\mathbb R$. Taylor's theorem at $t=1/L_a$ yields $f(1/L_a)-f(0)\ge\Gamma/L_a-\frac12 L_a\Gamma/L_a^2=\Gamma/(2L_a)$. Expanding $\Gamma=\|X\|_F^2$ via~\eqref{eq:moment_fourier} and Parseval's identity $\sum_{m=1}^{N-1}|c_m|^2=\|\varepsilon\|_2^2/N$ gives
\begin{equation}
 \Gamma=\sum_{m=1}^{N-1}|c_m|^2\sum_{i=0}^{N-1}(w_i-w_{i-m})^2
 \ge\frac{\omega_a}{N}\|\varepsilon\|_2^2,
 \label{eq:commutator_bound}
\end{equation}
proving~\eqref{eq:loss_bounds}. Along $\kappa=\kappa_0\mathbf1+\delta g$, $N(\bar\kappa-\kappa_H)=\delta^2\|g\|_2^2/\kappa_0+O(\delta^3)$, so both bounds scale as $\Theta(\delta^2)$ whenever $\omega_a>0$.
\end{proof}

Equation~\eqref{eq:full_quad_ub}, which we refer to as the \emph{full-$B$ upper bound}, factors OFDM's loss ceiling into \emph{symbol-statistics heterogeneity} $\bar\kappa-\kappa_H$ and \emph{lag-weight sensitivity} $(w^\circ)^TB_a^\dagger w^\circ$. These factors mirror Theorem~\ref{thm:classification}: equal fourth moments give $\bar\kappa-\kappa_H=0$, whereas linear weights $a_k=ck$ give $w^\circ=0$, so $U_a^{\mathrm{quad}}(\kappa)$ vanishes in both regimes. Note also that~\eqref{eq:power_stability} bounds entrywise power deviations ($|U_{ij}|^2\approx 1/N$) rather than Frobenius distance to $\mathcal F_N$, as non-Fourier complex Hadamard matrices ($N\ge 4$) also have $|U_{ij}|^2\equiv 1/N$.

\subsection{Closed-Form Prefix Bounds and Doubly Stochastic Relaxation}
While~\eqref{eq:full_quad_ub} captures exact curvature on $\mathbf1^\perp$, it ignores the nonnegativity constraint $P(U)_{ij}\ge 0$. Combining~\eqref{eq:full_quad_ub} with the Birkhoff constraint $P(U)\in\mathcal B_N$ yields closed-form prefix bounds and a convex doubly stochastic upper bound.

\begin{proposition}[Doubly stochastic and closed-form prefix bounds]\label{prop:ds_bounds}
Let $N\ge 3$ and $\kappa\in(0,1]^N$ be nonconstant.
\begin{enumerate}
\item \emph{Doubly stochastic quadratic program (DS-QP) upper bound:} For every $a\in\mathcal A_N\setminus\{0\}$,
\begin{align}
 R_a(\kappa)&\le U_a^{\mathrm{DS}}(\kappa)\le U_a^{\mathrm{quad}}(\kappa),\notag\\
 U_a^{\mathrm{DS}}(\kappa)&:=\max_{P\in\mathcal B_N}\sum_{j=1}^N\Bigl[\varepsilon_j(w^\circ)^T\zeta_j-\kappa_j\zeta_j^TB_a\zeta_j\Bigr],
 \label{eq:ds_qp}
\end{align}
with $\zeta_j=P_{:,j}-\mathbf1/N$. If $\kappa$ takes $M$ distinct values $\{\tilde\kappa_g\}_{g=1}^M$ with multiplicities $n=(n_1,\ldots,n_M)^T$, convexity reduces~\eqref{eq:ds_qp} exactly to $\max_{\widetilde P\in\mathcal T}F(\widetilde P)$ over $\mathcal T=\{\widetilde P\in\mathbb R_{\ge 0}^{N\times M}:\widetilde P\mathbf1_M=\mathbf1_N,\,\mathbf1_N^T\widetilde P=n^T\}$, where $F(\widetilde P):=\sum_{g=1}^M\bigl[(\tilde\kappa_g-\bar\kappa)(w^\circ)^Td_g-\frac{\tilde\kappa_g}{n_g}d_g^TB_ad_g\bigr]$ with $d_g=\widetilde P_{:,g}-\frac{n_g}{N}\mathbf1_N$. For an equal-count two-constellation mixture (even $N$, $\tilde\kappa_1>\tilde\kappa_2$, $n_1=n_2=N/2$),
\begin{multline}
 U_a^{\mathrm{DS}}(\kappa)
 =\max_{\substack{\mathbf1^Tz=0\\|z_i|\le 1/N}}
 \frac N2\Bigl[(\tilde\kappa_1-\tilde\kappa_2)(w^\circ)^Tz\\
 -(\tilde\kappa_1+\tilde\kappa_2)z^TB_az\Bigr].
 \label{eq:ds_two_group}
\end{multline}
\item \emph{Closed-form relative-loss bounds for equal-weight prefixes:} For $a_k=\mathbf1_{\{k\le K\}}$ ($1\le K<N$), write $R_{N,K}=R_a$, $\mathcal L_{N,K}=\mathcal L_a$, and $B_{N,K}=B_a$, and note that $B_{N,K}^\dagger$ coincides with $(B_{N,K}|_{\mathbf1^\perp})^{-1}$ on $\mathbf1^\perp$. Then:
\begin{enumerate}
\item \emph{Full aperiodic EISL ($K=N-1$):} We have $(w^\circ)^TB_{N,N-1}^\dagger w^\circ=\frac{2(N-1)(N-2)}{3N}$ exactly, giving
\begin{equation}
 \mathcal L_{N,N-1}(\kappa)
 \le\frac{(N-2)(\bar\kappa-\kappa_H)}{3N-(2N-1)\bar\kappa}
 <\frac{\bar\kappa-\kappa_H}{3-2\bar\kappa}.
 \label{eq:full_eisl_closed}
\end{equation}
\item \emph{First adjacent lag ($K=1$):} Ordering $\kappa_{(1)}\le\cdots\le\kappa_{(N)}$,
\begin{align}
 R_{N,1}(\kappa)&\le\frac{N-1}{N}\bigl(2\bar\kappa-\kappa_{(1)}-\kappa_{(2)}\bigr),\notag\\
 \mathcal L_{N,1}(\kappa)&\le\frac{2\bar\kappa-\kappa_{(1)}-\kappa_{(2)}}{N\bigl(1-\frac{N-1}{N}\bar\kappa\bigr)}.
 \label{eq:lag1_closed}
\end{align}
\item \emph{General prefix ($1\le K<N$):} $(w^\circ)^TB_{N,K}^\dagger w^\circ<4N$, so
\begin{align}
 R_{N,K}(\kappa)&<N^2(\bar\kappa-\kappa_H),\notag\\
 \mathcal L_{N,K}(\kappa)&<\frac{2(\bar\kappa-\kappa_H)}{(1-\bar\kappa)(K/N)}.
 \label{eq:uniform_prefix}
\end{align}
\end{enumerate}
\end{enumerate}
\end{proposition}

\begin{proof}
Since $P(U)\in\mathcal B_N$ for all $U\in\mathcal U(N)$,~\eqref{eq:ds_qp} follows from~\eqref{eq:quad_majorant}. With $I_g=\{j:\kappa_j=\tilde\kappa_g\}$ and $\bar\zeta^{(g)}:=\frac1{n_g}\sum_{j\in I_g}\zeta_j$, setting $\widetilde P_{:,g}=\sum_{j\in I_g}P_{:,j}=n_g(\bar\zeta^{(g)}+\mathbf1_N/N)$ gives $\widetilde P\in\mathcal T$; by Jensen's inequality on $\zeta\mapsto\zeta^TB_a\zeta$, replacing each $P_{:,j}$ ($j\in I_g$) with $\widetilde P_{:,g}/n_g$ preserves membership in $\mathcal B_N$ without decreasing the objective, proving the $N\times M$ reduction. For $M=2$ and $n_1=n_2=N/2$, setting $z:=\bar\zeta^{(1)}=-\bar\zeta^{(2)}$ gives $d_1=-d_2=\frac N2 z$, where $\widetilde P=\frac12\mathbf1_N\mathbf1_2^T+\frac N2[z,-z]\ge 0$ reduces to $|z_i|\le 1/N$ and yields~\eqref{eq:ds_two_group}.

For $K=1$,~\eqref{eq:w} gives $w_0=w_{N-1}=(N-1)/N^2$ and $w_i=(N-1)(N+1)/N^2$ ($1\le i\le N-2$), so $(w^\circ)^T\zeta_j=\frac{2(N-1)}{N^2}-\frac{N-1}{N}(P_{0,j}+P_{N-1,j})$ via $\mathbf1^T\zeta_j=0$. Dropping $-\kappa_j\zeta_j^TB_{N,1}\zeta_j\le 0$ in~\eqref{eq:ds_qp} and setting $e_j:=P_{0,j}+P_{N-1,j}$ ($0\le e_j\le 1$, $\sum_{j=1}^N e_j=2$ on $\mathcal B_N$) reduces maximizing $-\frac{N-1}{N}\sum_j\varepsilon_j e_j=\frac{N-1}{N}(2\bar\kappa-\sum_j\kappa_j e_j)$ to placing $e_j=1$ on $\kappa_{(1)},\kappa_{(2)}$, giving~\eqref{eq:lag1_closed} upon dividing by $\operatorname{EISL}_{1,\kappa}(V)=(N-1)(1-\frac{N-1}{N}\bar\kappa)$.

For general prefixes, expressing $Nd^TB_{N,K}d$ in cumulative coordinates via Lemma~\ref{lem:cumulative} and the complete-graph Laplacian identity~\cite{ref25} yields a decoupled sum-of-squares form (Supplementary Lemma~\ref{lem:prefix_sos}). At $K=N-1$, this form diagonalizes on the antisymmetric subspace to give $(w^\circ)^TB_{N,N-1}^\dagger w^\circ=\frac{2(N-1)(N-2)}{3N}$ and~\eqref{eq:full_eisl_closed}, while a two-regime Cauchy--Schwarz analysis yields $(w^\circ)^TB_{N,K}^\dagger w^\circ<4N$ and~\eqref{eq:uniform_prefix} (Supplementary Section~\ref{app:prefix}, Lemma~\ref{lem:prefix_asymptotics}).
\end{proof}

Proposition~\ref{prop:ds_bounds} yields analytical large-$N$ guarantees without solving the nonconvex unitary problem. For full aperiodic EISL with any nonconstant mixture $\kappa_j\in[\kappa_L,\kappa_U]$ ($0<\kappa_L<\kappa_U\le 1$) and mean $\bar\kappa\in(\kappa_L,\kappa_U)$, convexity of $x\mapsto 1/x$ gives the secant bound $\frac1N\sum_j\kappa_j^{-1}\le\frac{\kappa_U-\bar\kappa}{\kappa_U-\kappa_L}\kappa_L^{-1}+\frac{\bar\kappa-\kappa_L}{\kappa_U-\kappa_L}\kappa_U^{-1}=\frac{\kappa_L+\kappa_U-\bar\kappa}{\kappa_L\kappa_U}$, so $\kappa_H\ge\frac{\kappa_L\kappa_U}{\kappa_L+\kappa_U-\bar\kappa}$ and~\eqref{eq:full_eisl_closed} yields
\begin{equation}
 \mathcal L_{N,N-1}(\kappa)<\frac{(\bar\kappa-\kappa_L)(\kappa_U-\bar\kappa)}{(\kappa_L+\kappa_U-\bar\kappa)(3-2\bar\kappa)}.
 \label{eq:full_eisl_secant}
\end{equation}
Maximizing~\eqref{eq:full_eisl_secant} over $\bar\kappa\in[\kappa_L,\kappa_U]$ certifies across all $N\ge 3$ that relative loss stays below $3.48\%$ for any QPSK/64-QAM mixture (peaking at $3.472\%$ near $63\%$ QPSK), below $3.76\%$ for any QPSK/256-QAM mixture, and below $0.13\%$ for any 16/64/256-QAM mixture. Evaluating the exact ceiling~\eqref{eq:full_eisl_closed} directly under equal symbol counts sharpens these guarantees to below $16/493\approx 3.25\%$ for QPSK/64-QAM (even $N\ge 4$) and below $0.095\%$ for 16/64/256-QAM ($3\mid N$). Bound~\eqref{eq:full_eisl_secant} also covers probabilistic shaping ($\mu_{4,j}<2$) and stays finite as $\kappa_L\to 0^+$. At $K=1$, whenever $\sup_N\bar\kappa_N<1$ (e.g., under fixed nondegenerate mixtures),~\eqref{eq:lag1_closed} implies $\mathcal L_{N,1}(\kappa)=O(1/N)\to 0$ even though OFDM is never strictly optimal. For any fixed prefix fraction $K/N\in(0,1]$ with $\bar\kappa$ bounded away from $1$,~\eqref{eq:uniform_prefix} gives the dimension-free scaling $\mathcal L_{N,K}(\kappa)=O(\bar\kappa-\kappa_H)$.

To certify numerical evaluations of~\eqref{eq:ds_qp} against solver error, note that $F$ is concave on $\mathbb R^{N\times M}$, so $F(\widetilde Q)\le F(\widetilde P)+\langle\nabla F(\widetilde P),\widetilde Q-\widetilde P\rangle$ for all $\widetilde Q\in\mathcal T$. Consequently, any $\widetilde P\in\mathbb R^{N\times M}$ and dual multipliers $\psi\in\mathbb R^M$ with $\phi_i:=\max_g([\nabla F(\widetilde P)]_{ig}-\psi_g)$ yield the rigorous upper bound
\begin{equation}
 U_a^{\mathrm{DS}}(\kappa)
 \le \bigl(F(\widetilde P)-\langle\nabla F(\widetilde P),\widetilde P\rangle\bigr)
 +\sum_{i=0}^{N-1}\phi_i+\sum_{g=1}^M n_g\psi_g.
 \label{eq:dual_cert}
\end{equation}
Section~\ref{sec:numerics} evaluates these closed-form and dual-certified bounds alongside multi-start unitary optimization across practical mixed constellations.
\section{Numerical Results}
\label{sec:numerics}

We evaluate the exact deterministic EISL reductions over OFDM, $G(U)=\allowbreak J_{a,\kappa}(U)-J_{a,\kappa}(V)$ and $\eta(U)=100\,G(U)/\operatorname{EISL}_{a,\kappa}(V)$, via~\eqref{eq:eisl}. Writing the expected lag-$k$ sidelobe level as $\operatorname{ESL}_k(U)=(N-k)-\sum_{j=1}^N\kappa_j|r_k(u_j)|^2$, we have $\operatorname{EISL}_{a,\kappa}(U)=\sum_{k=1}^{N-1}a_k\operatorname{ESL}_k(U)$. Any feasible unitary basis $U_m\in\mathcal U(N)$, obtained from the explicit step $U_{\mathrm{corr}}$, 1-D geodesic search along $e^{tX}V$, or multi-start Riemannian conjugate-gradient ascent~\cite{ref26}, yields a lower bound on $R_a(\kappa)$:
\[
\max_{m} G(U_m)\le R_a(\kappa)\le U_a^{\mathrm{DS}}(\kappa)\le U_a^{\mathrm{quad}}(\kappa).
\]
Optimization methodology, dual-certificate computation, and benchmark definitions are detailed in Supplementary Section~\ref{supp:numerics}. All reported loss intervals below are rounded conservatively outward so both endpoints remain valid bounds.

\begin{figure}[t]
\centering
\includegraphics[width=0.72\columnwidth]{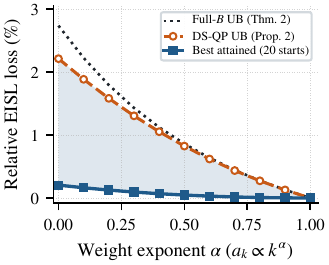}
\caption{Transition to linear-weight optimality under non-prefix weights $a_k=k^\alpha$ ($0\le\alpha\le 1$, $N=16$, equal-count QPSK/64-QAM): best attained reduction over 20 starts per $\alpha<1$ ($\alpha=1$ exact by Theorem~\ref{thm:classification}), DS-QP upper bound~\eqref{eq:ds_qp}, and full-$B$ upper bound~\eqref{eq:full_quad_ub} (abbreviated ``UB'' in legend).}
\label{fig:alpha-transition}
\end{figure}

\begin{figure*}[t]
\centering
\includegraphics[width=\textwidth]{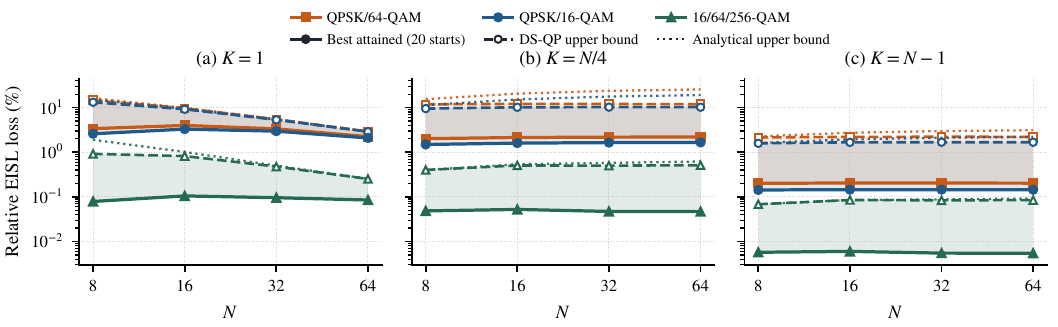}
\caption{Global OFDM loss bounds across 36 settings of block length $N$, prefix length $K$, and mixed uniform constellations. Dotted curves show analytical upper bounds—closed-form~\eqref{eq:lag1_closed} for $K=1$, full-$B$~\eqref{eq:full_quad_ub} for $K=N/4$, and closed-form~\eqref{eq:full_eisl_closed} for $K=N-1$; dashed curves show DS-QP upper bounds~\eqref{eq:ds_qp} via~\eqref{eq:dual_cert} (gap $<10^{-11}$); solid curves show best attained $\eta(U)$ over 20 starts (10 Fourier-seeded, 10 Haar-random unitary; normalized gradient residual $\le 10^{-6}$). Shaded ribbons enclose $100\,\mathcal L_{N,K}(\kappa)$ between best attained and DS-QP bounds.}
\label{fig:sweep}
\end{figure*}

\subsection{Perturbation Scaling and Transition to Linear-Weight Optimality}

Fig.~\ref{fig:alpha-transition} and Supplementary Fig.~\ref{fig:supp-scaling} test the two structural robustness mechanisms of Theorems~\ref{thm:classification} and~\ref{thm:quadratic}. Supplementary Fig.~\ref{fig:supp-scaling}(a) perturbs $\kappa=0.8\,\mathbf{1}+\delta g$ at $N=12$, $K=4$ along the smooth profile $g_{\mathrm{smooth}}$ defined in Supplementary Section~\ref{supp:numerics}. All three attained curves ($U_{\mathrm{corr}}$, 1-D geodesic search, and full unitary search ) track the analytical bounds~\eqref{eq:full_quad_ub} and~\eqref{eq:loss_bounds} with small-$\delta$ log--log slope $2$, confirming $\Theta(\delta^2)$ loss. Correspondingly, Supplementary Fig.~\ref{fig:supp-scaling}(b) shows that the entrywise power deviation $Z(U)=\|P(U)-\mathbf1\mathbf1^T/N\|_F$ of the converged unitary-search basis scales linearly (slope $1$) across smooth, grouped, and alternating profiles. Although $R_a(\kappa)$ and both upper bounds are permutation-invariant, local ascent from a fixed Fourier assignment depends on the DFT spectrum of $\varepsilon$, explaining the vertical offset between the grouped and alternating curves. Finally, sweeping the power-law weights $a_k=k^\alpha$ in Fig.~\ref{fig:alpha-transition} confirms that the attained gain and both upper bounds decrease monotonically from unweighted full EISL ($\alpha=0$) to exact zero at $\alpha=1$.

\subsection{Mixed Constellations and Global Loss Bounds}

Fig.~\ref{fig:sweep} brackets $100\,\mathcal L_{N,K}(\kappa)$ between 20-start search and the dual-certified DS-QP bound~\eqref{eq:ds_qp} across the 36 benchmarks in Supplementary Table~\ref{tab:supp-benchmarks}, separating three regimes:

\emph{First lag ($K=1$), Fig.~\ref{fig:sweep}(a): relative loss decays as $O(1/N)$.} Consistent with~\eqref{eq:lag1_closed}, increasing $N$ to $64$ tightens the bracket to $[2.24\%,2.93\%]$ for QPSK/64-QAM (where closed-form and DS-QP bounds nearly coincide) and $[2.09\%,2.89\%]$ for QPSK/16-QAM. Under the smaller kurtosis contrast of 16/64/256-QAM, the bracket shrinks further to $[0.085\%,0.253\%]$.

\emph{Intermediate prefix ($K=N/4$), Fig.~\ref{fig:sweep}(b): widest loss regime, substantially tightened by DS-QP.} While the analytical full-$B$ bound for QPSK/64-QAM grows from $15.5\%$ at $N=8$ to $25.6\%$ at $N=64$, both attained gains and the DS-QP bound stay nearly flat. Enforcing $P(U)\in\mathcal B_N$ thus roughly halves the relaxation gap by $N=64$. Across all tested $N$, loss is bracketed within $[2.01\%,12.15\%]$ for QPSK/64-QAM, $[1.49\%,10.27\%]$ for QPSK/16-QAM, and below $0.52\%$ for 16/64/256-QAM.

\emph{Full EISL ($K=N-1$), Fig.~\ref{fig:sweep}(c): OFDM remains globally near-optimal at all block lengths.} Across all tested $N$, DS-QP certifies global loss at most $2.23\%$ for QPSK/64-QAM and $1.69\%$ for QPSK/16-QAM, alongside the dimension-free ceiling $<3.48\%$ from~\eqref{eq:full_eisl_secant}. For 16/64/256-QAM, the DS-QP bound stays below $0.086\%$ (and $<0.13\%$ for any mixture via~\eqref{eq:full_eisl_secant}). Across all 36 benchmarks, the 16/64/256-QAM mixtures exhibit sub-$1\%$ bounds due to small kurtosis contrast, and Haar-random starts exceed Fourier-seeded starts by at most $0.003$ percentage points (never for $N\ge 16$ or QPSK/QAM; Supplementary Section~\ref{supp:numerics}). The remaining gap to $U_a^{\mathrm{DS}}(\kappa)$ reflects omitting $R_k(u_j)$ and relaxing unitarily realizable power matrices to $\mathcal B_N$.

\begin{figure}[t]
\centering
\includegraphics[width=0.94\columnwidth]{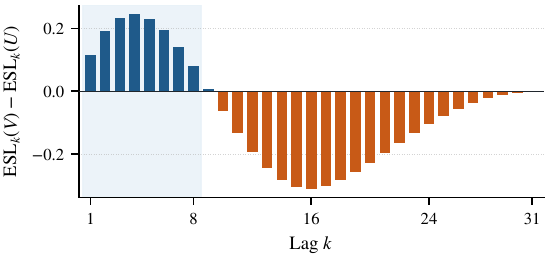}
\caption{Per-lag expected sidelobe level difference $\operatorname{ESL}_k(V)-\operatorname{ESL}_k(U)$ for the best 20-start prefix-optimized basis $U$ at $N=32$, $K=8$ (shaded), and equal-count QPSK/64-QAM (positive bars improve on OFDM).}
\label{fig:lag-tradeoff}
\end{figure}

\subsection{Sidelobe Redistribution Under Localized Prefix Optimization}

Although localized prefixes ($K=1$ and $K=N/4$) admit larger in-window gains than full EISL, Fig.~\ref{fig:lag-tradeoff} shows that prefix-targeted unitary optimization shifts sidelobe energy outside the window rather than suppressing it globally. In every tested localized setting, in-window reductions are outweighed by out-of-window inflation, producing a net full-EISL penalty. For $N=32$, $K=8$, and equal-count QPSK/64-QAM, every in-window lag ($k\le 8$) improves ($-2.18\%$ prefix EISL). Aggregate out-of-window energy ($k>8$), however, inflates by $+2.04\%$ relative to OFDM's baseline $\sum_{k>K}\operatorname{ESL}_k(V)$, worsening full EISL by $+0.84\%$. Across all 24 localized benchmarks (Supplementary Section~\ref{supp:numerics}), out-of-window energy rises by up to $2.13\%$ at $K=N/4$ and $18.23\%$ at $K=1$, increasing full EISL by up to $18.0\%$. These numerical findings directly inform when retaining standard OFDM is preferable in practice.

\section{Conclusion}
\label{sec:conclusion}

Unequal symbol fourth moments break the strict global optimality of OFDM for finite-block aperiodic ranging whenever lag weights are nonlinear, yet the resulting optimality loss remains analytically bounded. Through a sharp column-wise diagonal majorant, we classified OFDM optimality on $\mathcal A_N$ and separated the loss upper bound into fourth-moment heterogeneity $\bar\kappa-\kappa_H$ and lag-weight sensitivity $(w^\circ)^TB_a^\dagger w^\circ$. We also established quadratic perturbation scaling and linear entrywise power stability, and derived closed-form prefix bounds together with a dual-certified DS-QP relaxation.

For system design under heterogeneous unit-power payloads, our analysis yields three practical guidelines:
\begin{enumerate}
\item \emph{Retain OFDM for unweighted full-lag ranging.} Dimension-free bounds certify minimal relative loss across all $N\ge 3$ ($<3.48\%$ for any QPSK/64-QAM mixture and $<0.13\%$ for any 16/64/256-QAM mixture), with DS-QP tightening the bounds further at finite block lengths.
\item \emph{Avoid non-Fourier redesign for first-lag suppression at moderate-to-large $N$.} Under fixed heterogeneous mixtures, first-lag relative loss vanishes as $O(1/N)$, leaving little room for basis optimization.
\item \emph{Weigh spillover and complexity before optimizing localized prefixes.} Although intermediate prefixes admit larger in-window reductions, prefix-targeted bases consistently inflate out-of-window sidelobes, worsen full-lag EISL, increase transform complexity, and couple subcarriers over frequency-selective channels.
\end{enumerate}

These guarantees apply under the zero-Doppler, integer-delay, unit-power model with expected aperiodic sidelobes. Extending the majorant framework to unequal symbol power loading and nonzero-Doppler ambiguity criteria remains for future work.

\appendix[Sum-of-Squares and Coercivity Proofs]
\label{app:majorant}

We supply the sum-of-squares lemmas for Step~2 of Proposition~\ref{prop:majorant} (Lemmas~\ref{lem:cumulative}--\ref{lem:gram}) and the range-inclusion and coercivity properties of $B_a$ for Theorem~\ref{thm:quadratic} (Lemma~\ref{lem:coercivity}).

For $z\in\mathbb C^N$ ($p_i=|z_i|^2$), expanding $|r_k(z)|^2$ gives
\begin{align}
 2\operatorname{Re}(\overline z_i z_{i+k}z_j\overline z_{j+k})&=p_ip_j+p_{i+k}p_{j+k}-|\overline z_i z_j-\overline z_{i+k}z_{j+k}|^2\notag\\
 &=p_ip_{j+k}+p_{i+k}p_j-|z_i z_{j+k}-z_{i+k}z_j|^2.
 \label{app:eq:squares}
\end{align}
Combining~\eqref{app:eq:squares} with weights $\vartheta_{ij}=(j-i)/N$ and $1-\vartheta_{ij}$—using $(p_ip_j+p_{i+k}p_{j+k})-(p_ip_{j+k}+p_{i+k}p_j)=(p_i-p_{i+k})(p_j-p_{j+k})$—yields $|r_k(z)|^2=P_k(p)-R_k(z)$ in~\eqref{eq:residual}--\eqref{eq:power_polynomial}. For any $d\in\mathbf1^\perp$, define its cumulative vector $h=(h_0,\ldots,h_N)^T$ ($d_i=h_{i+1}-h_i$) and reflection parts under $j\mapsto N-j$ by
\begin{equation}
 h_j=\sum_{i=0}^{j-1}d_i,\quad h_0=h_N=0,\quad h_j^\pm=\frac{h_j\pm h_{N-j}}2.
 \label{app:eq:cumulative}
\end{equation}

\begin{lemma}[Cumulative single-lag formula]
\label{lem:cumulative}
For $1\le k<N$, every $d\in\mathbf1^\perp$ with cumulative vector $h$ in~\eqref{app:eq:cumulative} and $P_k$ in~\eqref{eq:power_polynomial} satisfies
\begin{align}
 -NP_k(d)&=T_k(h):=\ell_k(h)+(k-1)h_kh_{N-k}\notag\\
 &\quad +(h_k-h_{N-k})\sum_{j=1}^{k-1}(h_j-h_{N-j}),
 \label{app:eq:cumulative-lag}
\end{align}
where $\ell_k(y):=\sum_{j=0}^{N-k}(y_{j+k}-y_j)^2$, and $T_k(y)$ denotes the right-hand side evaluated at any $y=(y_0,\ldots,y_N)^T\in\mathbb R^{N+1}$.
\end{lemma}

\begin{proof}
Because $d_i=h_{i+1}-h_i$ and $h_0=h_N=0$, the first product in~\eqref{eq:power_polynomial} is $(h_{N-k}-h_0)(h_N-h_k)=-h_kh_{N-k}$. For the second sum, writing $j-i=\sum_{t=i+1}^j 1$ gives $\sum_{0\le i<j<m}(j-i)\delta_i\delta_j=\sum_{t=1}^{m-1}(\sum_{i=0}^{t-1}\delta_i)(\sum_{j=t}^{m-1}\delta_j)$ for any real $\delta_0,\ldots,\delta_{m-1}$. Setting $\delta_i=d_i-d_{i+k}$ ($m=N-k$) and $\Delta_t=h_{t+k}-h_t$ yields $\sum_{i=0}^{t-1}\delta_i=h_k-\Delta_t$ and $\sum_{j=t}^{N-k-1}\delta_j=h_{N-k}+\Delta_t$. Multiplying~\eqref{eq:power_polynomial} by $-N$ and expanding $(h_k-\Delta_t)(h_{N-k}+\Delta_t)=h_kh_{N-k}+(h_k-h_{N-k})\Delta_t-\Delta_t^2$ over $t=1,\ldots,N-k-1$ (using $N-(N-k-1)=k+1$) gives
\begin{multline*}
 -NP_k(d)=(k+1)h_kh_{N-k}+\sum_{t=1}^{N-k-1}\Delta_t^2\\
 -(h_k-h_{N-k})\sum_{t=1}^{N-k-1}\Delta_t.
\end{multline*}
Reindexing yields $\sum_{t=1}^{N-k-1}\Delta_t=\sum_{j=k+1}^{N-1}h_j-\sum_{j=1}^{N-k-1}h_j=\sum_{j=N-k}^{N-1}h_j-\sum_{j=1}^{k}h_j=-\sum_{j=1}^{k}(h_j-h_{N-j})=-(h_k-h_{N-k})-\sum_{j=1}^{k-1}(h_j-h_{N-j})$. Substituting this into the last term adds $(h_k-h_{N-k})^2=h_k^2+h_{N-k}^2-2h_kh_{N-k}$, which reduces $(k+1)h_kh_{N-k}$ to $(k-1)h_kh_{N-k}$. Since $\Delta_0^2=h_k^2$ and $\Delta_{N-k}^2=h_{N-k}^2$, combining $h_k^2+\sum_{t=1}^{N-k-1}\Delta_t^2+h_{N-k}^2=\ell_k(h)$ yields~\eqref{app:eq:cumulative-lag}.
\end{proof}

\begin{lemma}[Truncated-ramp decomposition]
\label{lem:ramp}
Fix $1\le K<N$, let $r=N-K-1$, and let $d\in\mathbf1^\perp$ have $h,h^\pm$ in~\eqref{app:eq:cumulative}. For $r\ge 1$, set $x=(h_1^-,\ldots,h_r^-)^T\in\mathbb R^r$ and define $A_{K,r}\in\mathbb R^{r\times r}$ for $1\le i,j\le r$ by
\begin{align}
 [A_{K,r}]_{ij}={}&K(K+1)\mathbf1_{\{i=j\}}+2\min(i,j)
 \notag\\
 &+2(N-i-j)\mathbf1_{\{i+j>r\}}.
 \label{app:eq:gram-matrix}
\end{align}
With $x^TA_{K,r}x:=0$ when $r=0$, we have $-N\sum_{k=1}^K kP_k(d)=\sum_{k=1}^K kT_k(h)$ with
\begin{align}
 \sum_{k=1}^K kT_k(h)={}&\sum_{k=1}^K k\ell_k(h^+)
 +\sum_{k=1}^K k(k-1)(h_k^+)^2\notag\\
 &+x^TA_{K,r}x.
 \label{app:eq:ramp-quadratic}
\end{align}
\end{lemma}

\begin{proof}
\emph{Step 1 (reflection decoupling).} Pairing $j$ with $N-k-j$ cancels cross terms in $\ell_k(h)$, while $h_kh_{N-k}=(h_k^+)^2-(h_k^-)^2$ and $h_j-h_{N-j}=2h_j^-$ decouple the rest, so $T_k(h)=T_k(h^+)+T_k(h^-)$. Evaluating~\eqref{app:eq:cumulative-lag} on $h^+$ gives the first two sums in~\eqref{app:eq:ramp-quadratic}.

\emph{Step 2 (full-ramp cancellation).} Set $y=h^-$ ($y_0=y_N=0$, $y_{N-j}=-y_j$), so~\eqref{app:eq:cumulative-lag} reads $T_k(y)=\ell_k(y)-(k-1)y_k^2+4y_k\sum_{j=1}^{k-1}y_j$. Summing $kT_k(y)$ over $k=1,\ldots,N-1$ and expanding $\sum_{k=1}^{N-1}k\ell_k(y)=\sum_{0\le i<j\le N}(j-i)(y_j-y_i)^2$ produces $y_m^2$ weights $\frac12[m(m+1)+(N-m)(N-m+1)]=m^2-Nm+\frac{N(N+1)}2$ and cross terms $-2\sum_{1\le i<j<N}(j-i)y_iy_j$. Adding $\sum_{k=1}^{N-1}k[-(k-1)y_k^2+4y_k\sum_{j=1}^{k-1}y_j]$ merges the cross terms via $4j-2(j-i)=2(i+j)$ into $2\sum_{1\le i<j<N}(i+j)y_iy_j=2(\sum_m y_m)(\sum_m m y_m)-2\sum_m m y_m^2=-2\sum_m m y_m^2$ (since $\sum_{m=1}^{N-1}y_m=0$ by antisymmetry), leaving
\begin{equation*}
 \sum_{k=1}^{N-1}kT_k(y)
 =(N+1)\sum_{m=1}^{N-1}\Bigl(\frac{N}{2}-m\Bigr)y_m^2=0,
\end{equation*}
where the last step pairs $m$ with $N-m$ using $y_{N-m}^2=y_m^2$.

\emph{Step 3 (tail flip and coefficient assembly).} Hence $\sum_{k=1}^KkT_k(y)=-\sum_{s=1}^{r}(N-s)T_{N-s}(y)$. Substituting $y_{N-j}=-y_j$ into~\eqref{app:eq:cumulative-lag} at lag $N-s$ ($1\le s\le r$), using $y_{j+N-s}=-y_{s-j}$ in $\ell_{N-s}(y)$ and $\sum_{j=1}^{N-s-1}y_j=\sum_{j=1}^s y_j$ (since $\sum_{j=1}^{N-1}y_j=0$), gives
\begin{align*}
 T_{N-s}(y)={}&2\sum_{j=1}^{s-1}y_j^2
 +2\sum_{j=1}^{s-1}y_jy_{s-j}-(N-s+1)y_s^2\\
 &-4y_s\sum_{j=1}^{s-1}y_j,
\end{align*}
which involves only $y_1,\ldots,y_s$. Summing $-(N-s)T_{N-s}(y)$ over $s=1,\ldots,r$ yields $y_i^2$ coefficients $K(K+1)+2i+2(N-2i)\mathbf1_{\{2i>r\}}=[A_{K,r}]_{ii}$ (via $2\sum_{s=i+1}^r(N-s)=(N-i)(N-i-1)-K(K+1)$ and the $s=2i$ term $-2(N-2i)\mathbf1_{\{2i\le r\}}$) and, for $1\le i<j\le r$, $y_iy_j$ coefficients $4(N-j)-4(N-i-j)\mathbf1_{\{i+j\le r\}}=4i+4(N-i-j)\mathbf1_{\{i+j>r\}}=2[A_{K,r}]_{ij}$ (from $s=j$ and $s=i+j$), establishing~\eqref{app:eq:ramp-quadratic}.
\end{proof}

\begin{lemma}[Explicit Gram factorization]
\label{lem:gram}
For $1\le K<N$ with $r=N-K-1\ge 1$, let $E_r\in\mathbb R^{r\times r}$ be the coordinate-reversal matrix ($[E_r]_{ij}=\mathbf1_{\{i+j=r+1\}}$), $P_\pm=(I_r\pm E_r)/2$, and $[H_r]_{ij}=\mathbf1_{\{i+j>r\}}$. Then every $x\in\mathbb R^r$ with $x_\pm=P_\pm x$ obeys
\begin{align}
 x^TA_{K,r}x={}&\|Kx_-+2P_-H_rx_+\|_2^2
 +(K+1)^2\|x_+\|_2^2
 \notag\\
 &+(K+1)(\mathbf1^Tx)^2,
 \label{app:eq:gram}
\end{align}
and in particular $A_{K,r}$ is strictly positive definite.
\end{lemma}

\begin{proof}
\emph{Step 1 (matrix identities).} Set $M_{ij}=\min(i,j)$ and $G_{ij}=\min(i,j)+(r+1-i-j)\mathbf1_{\{i+j>r\}}$, so $A_{K,r}=K(K+1)I_r+2G+2KH_r$ via $N=K+r+1$. Direct counting gives $H_r^2=M$ (from $k>r-\min(i,j)$) and $H_r+E_rH_rE_r=\mathbf1\mathbf1^T+E_r$ (since $\mathbf1_{\{i+j>r\}}+\mathbf1_{\{i+j\le r+1\}}=1+\mathbf1_{\{i+j=r+1\}}$). Checking $i+j\le r$ vs.\ $i+j>r$ in $2P_+MP_+=\frac12(M+E_rM+ME_r+E_rME_r)$ further yields $G=2P_+MP_+-\frac{r+1}{2}\mathbf1\mathbf1^T$.

\emph{Step 2 (subspace projection and square completion).} Writing $C=P_+H_rP_-$ and using $P_\pm E_r=\pm P_\pm$ and $P_-\mathbf1=0$, we obtain $P_+H_rP_+=\frac12(\mathbf1\mathbf1^T+P_+)$ and $P_-H_rP_-=-\frac12P_-$. Expanding $P_+H_r(P_++P_-)H_rP_+=P_+MP_+$ via $(\mathbf1\mathbf1^T+P_+)^2=(r+2)\mathbf1\mathbf1^T+P_+$ gives $2G=4CC^T+P_++\mathbf1\mathbf1^T$. Projecting $A_{K,r}$ onto $\operatorname{range}(P_\pm)$ therefore yields $P_+A_{K,r}P_+=4CC^T+(K+1)^2P_++(K+1)\mathbf1\mathbf1^T$, $P_-A_{K,r}P_-=K^2P_-$, and $P_+A_{K,r}P_-=2KC$. Completing the square across $x_+$ and $x_-$ (using $C^Tx_+=P_-H_rx_+$ and $\mathbf1^Tx_+=\mathbf1^Tx$) yields~\eqref{app:eq:gram}, whose vanishing forces $x_+=0$ and then $x_-=0$ since $K\ge 1$.
\end{proof}

\begin{lemma}[Range inclusion and coercivity on $\mathcal A_N$]
\label{lem:coercivity}
Let $N\ge 3$ and $a\in\mathcal A_N\setminus\{0\}$ with $b_k=a_k/k$ ($1\le k<N$), $b_N=0$, and $w^\circ,B_a$ from Section~\ref{sec:loss}. Then: (i) $w^\circ\in\operatorname{range}(B_a)$; and (ii) $B_a|_{\mathbf1^\perp}$ is strictly positive definite ($\beta_a:=\lambda_{\min}(B_a|_{\mathbf1^\perp})>0$) if and only if $b_1>b_{\lfloor N/2\rfloor+1}$, which holds in particular for every nontrivial nonincreasing weight vector and every $a_k=k^\alpha$ ($0<\alpha<1$).
\end{lemma}

\begin{proof}
Setting $\gamma_K=b_K-b_{K+1}\ge 0$, the ramp decomposition $a_k=\sum_{K=1}^{N-1}\gamma_K k\mathbf1_{\{k\le K\}}$ and Lemma~\ref{lem:ramp} give $Nd^TB_ad=\sum_{K=1}^{N-1}\gamma_K\sum_{k=1}^K kT_k(h)$ for all $d\in\mathbf1^\perp$. By Lemmas~\ref{lem:ramp}--\ref{lem:gram}, any $d\in\ker(B_a)\cap\mathbf1^\perp$ obeys $\sum_{k=1}^K kT_k(h)=0$ whenever $\gamma_K>0$. Since $a\ne 0$ implies $\gamma_K>0$ for at least one $K$, the $k=1$ difference squares in $\sum_{k=1}^K k\ell_k(h^+)$ with $h_0^+=0$ force $h^+=0$, while $A_{K,N-K-1}\succ 0$ forces $h_1^-=\cdots=h_{N-K-1}^-=0$ for every active ramp ($\gamma_K>0$, $K<N-1$).

\emph{Part (i).} Summation by parts with $h_0=h_N=0$ and pairing $m$ with $N-m$ via $w_{N-m}-w_{N-m-1}=-(w_m-w_{m-1})$ from~\eqref{eq:w_differences} (with $w_{N/2}-w_{N/2-1}=0$ for even $N$) gives, for all $d\in\mathbf1^\perp$,
\begin{align}
 (w^\circ)^Td&=-\sum_{m=1}^{N-1}(w_m-w_{m-1})h_m\notag\\
 &=-2\sum_{m=1}^{\lfloor(N-1)/2\rfloor}(w_m-w_{m-1})h_m^-,
 \label{app:eq:w_by_parts}
\end{align}
where $w_m-w_{m-1}=\frac{m(N-m)}{N}(b_m-b_{N-m})$. For $d\in\ker(B_a)\cap\mathbf1^\perp$, whenever $1\le m<N/2$ satisfies $b_m>b_{N-m}$, some $K\in\{m,\ldots,N-m-1\}$ has $\gamma_K>0$ (since $b_m-b_{N-m}=\sum_{K=m}^{N-m-1}\gamma_K$); then $m\le N-K-1$ forces $h_m^-=0$. Since also $(w^\circ)^T\mathbf1=0$, we obtain $(w^\circ)^Td=0$ for all $d\in\ker(B_a)$, i.e., $w^\circ\in\operatorname{range}(B_a)$.

\emph{Part (ii).} Since $h^-$ has $\lfloor(N-1)/2\rfloor$ independent coordinates $(h_1^-,\ldots,h_{\lfloor(N-1)/2\rfloor}^-)$ (with $h_{N/2}^-=0$ for even $N$), Lemmas~\ref{lem:ramp}--\ref{lem:gram} imply $\ker(B_a)\cap\mathbf1^\perp=\{0\}$ if and only if some active ramp has $N-K-1\ge\lfloor(N-1)/2\rfloor$, equivalently $K\le\lfloor N/2\rfloor$, i.e., $b_1>b_{\lfloor N/2\rfloor+1}$ (since $b_1-b_{\lfloor N/2\rfloor+1}=\sum_{K=1}^{\lfloor N/2\rfloor}\gamma_K$). For any nontrivial nonincreasing $a$, $a_1>0$ gives $b_1=a_1>a_{\lfloor N/2\rfloor+1}/(\lfloor N/2\rfloor+1)=b_{\lfloor N/2\rfloor+1}$; the same holds for $a_k=k^\alpha$ ($0<\alpha<1$).
\end{proof}

This supplementary document accompanies the main manuscript with two self-contained sections. Section~\ref{app:prefix} proves the prefix sum-of-squares quadratic form and closed-form prefix bounds (Lemmas~\ref{lem:prefix_sos}--\ref{lem:prefix_asymptotics}) supporting Proposition~\ref{prop:ds_bounds}. Section~\ref{supp:numerics} details the Riemannian optimization algorithm, dual-multiplier certification for the doubly stochastic relaxation, benchmark configurations (Table~\ref{tab:supp-benchmarks}), and perturbation-scaling plots (Fig.~\ref{fig:supp-scaling}) supporting Sections~\ref{sec:loss} and~\ref{sec:numerics}. Equations, theorems, propositions, lemmas, figures, tables, and references without an ``S'' prefix follow the numbering of the main manuscript.
\setcounter{equation}{0}
\section{Prefix Quadratic Form and Closed-Form Prefix Bounds}
\label{app:prefix}

We establish the explicit sum-of-squares prefix quadratic form $C_{N,K}(h)$ and prove the closed-form prefix bounds~\eqref{eq:full_eisl_closed} and~\eqref{eq:uniform_prefix} in Proposition~\ref{prop:ds_bounds}, using the cumulative coordinates~\eqref{app:eq:cumulative} and Lemma~\ref{lem:cumulative} from the main-paper Appendix.

\begin{lemma}[Prefix sum-of-squares quadratic form]
\label{lem:prefix_sos}
For every $N\ge 3$, equal-weight prefix $a_k=\mathbf1_{\{k\le K\}}$ ($1\le K<N$) with $B_{N,K}=B_a$, and $d\in\mathbf1^\perp$ with $h,h^\pm$ in~\eqref{app:eq:cumulative}, we have
\begin{align}
 Nd^TB_{N,K}d&=C_{N,K}(h)\notag\\
 &:=L_K(h^+)+\sum_{k=1}^K(k-1)(h_k^+)^2\notag\\
 &\quad +L_K^{\mathrm{out}}(h^-)+\sum_{k=1}^K(K-k)(h_k^-)^2\notag\\
 &\quad +\left(\sum_{k=1}^Kh_k^-\right)^2>0\qquad(d\ne 0),
 \label{app:eq:prefix-quadratic}
\end{align}
where $L_K(y):=\sum_{k=1}^K\ell_k(y)$ and $L_K^{\mathrm{out}}(y):=\sum_{\substack{0\le i<j\le N\\ j-i\le K,\ j>K}}(y_j-y_i)^2$ for $y\in\mathbb R^{N+1}$.
\end{lemma}

\begin{proof}
Summing~\eqref{app:eq:cumulative-lag} over $k=1,\ldots,K$ and separating $h^\pm$ (using $4\sum_{1\le j<k\le K}h_j^-h_k^-=2(\sum_{k=1}^Kh_k^-)^2-2\sum_{k=1}^K(h_k^-)^2$) gives an antisymmetric contribution $L_K(h^-)-\sum_{k=1}^K(k+1)(h_k^-)^2+2(\sum_{k=1}^Kh_k^-)^2$. Because $j-i\le K$ holds automatically whenever $0\le i<j\le K$, we split
\[
 L_K(y)=\sum_{\substack{0\le i<j\le N\\ j-i\le K}}(y_j-y_i)^2
 =\sum_{0\le i<j\le K}(y_j-y_i)^2+L_K^{\mathrm{out}}(y).
\]
Applying the complete-graph Laplacian identity~\begin{NoHyper}\cite{ref25}\end{NoHyper} $\sum_{0\le i<j\le K}(y_j-y_i)^2=(K+1)\sum_{j=0}^Ky_j^2-(\sum_{j=0}^Ky_j)^2$ to $y=h^-$ ($h_0^-=0$) gives $L_K(h^-)=(K+1)\sum_{k=1}^K(h_k^-)^2-(\sum_{k=1}^Kh_k^-)^2+L_K^{\mathrm{out}}(h^-)$ and yields~\eqref{app:eq:prefix-quadratic}. Strict positivity for $d\ne 0$ follows from Lemma~\ref{lem:coercivity} of the main paper.
\end{proof}

\begin{lemma}[Closed-form prefix bounds]
\label{lem:prefix_asymptotics}
For $N\ge 3$, $1\le K<N$, and nonconstant $\kappa\in(0,1]^N$, the prefix bounds~\eqref{eq:full_eisl_closed} and~\eqref{eq:uniform_prefix} hold.
\end{lemma}

\begin{proof}
Write $\operatorname{EISL}_{K,\kappa}:=\operatorname{EISL}_{a,\kappa}$ for $a_k=\mathbf1_{\{k\le K\}}$. Because $w^\circ$ is symmetric ($w_i^\circ=w_{N-1-i}^\circ$), $(w^\circ)^Td$ vanishes on $h^+$ by~\eqref{app:eq:w_by_parts}, while $C_{N,K}(h)=C_{N,K}(h^+)+C_{N,K}(h^-)$ with $C_{N,K}(h^+)\ge 0$; hence maximizing $((w^\circ)^Td)^2/(d^TB_{N,K}d)=(w^\circ)^TB_{N,K}^\dagger w^\circ$ over $d\in\mathbf1^\perp\setminus\{0\}$ restricts to $h^+=0$, where $Nd^TB_{N,K}d=C_{N,K}(h^-)$ and $(w^\circ)^Td$ is given by~\eqref{app:eq:w_by_parts}. Setting $m_0=\lfloor(N-1)/2\rfloor$ and $K'=\min(K,N-K-1)$,~\eqref{eq:w_differences} with $b_k=k^{-1}\mathbf1_{\{k\le K\}}$ gives for $1\le m\le m_0$:
\begin{equation*}
 w_m-w_{m-1}=
 \begin{cases}
 (N-m)/N, & m\le K',\\
 0, & K<m\le m_0,\\
 (N-2m)/N, & N-K\le m\le m_0.
 \end{cases}
\end{equation*}

\emph{Proof of~\eqref{eq:full_eisl_closed}.}
At $K=N-1$, antisymmetry ($h_{N-k}^-=-h_k^-$, with $h_{N/2}^-=0$ for even $N$) gives $u:=\sum_{k=1}^{N-1}h_k^-=0$, $L_{N-1}^{\mathrm{out}}(h^-)=\sum_{i=1}^{N-1}(h_N^--h_i^-)^2=2\sum_{m=1}^{m_0}(h_m^-)^2$ (since every term in $L_{N-1}^{\mathrm{out}}$ has $j=N$ with $h_N^-=0$), and $\sum_{k=1}^{N-1}(N-1-k)(h_k^-)^2=(N-2)\sum_{m=1}^{m_0}(h_m^-)^2$ (pairing $k=m$ with $N-m$). Thus~\eqref{app:eq:prefix-quadratic} diagonalizes to $C_{N,N-1}(h^-)=N\sum_{m=1}^{m_0}(h_m^-)^2$, so $d^TB_{N,N-1}d=C_{N,N-1}(h^-)/N=\sum_{m=1}^{m_0}(h_m^-)^2$. With $w_m-w_{m-1}=(N-2m)/N$ in~\eqref{app:eq:w_by_parts}, Cauchy--Schwarz holds with equality:
\begin{align*}
 (w^\circ)^TB_{N,N-1}^\dagger w^\circ
 &=\frac{4}{N^2}\sum_{m=1}^{m_0}(N-2m)^2\\
 &=\frac{2(N-1)(N-2)}{3N}.
\end{align*}
Substituting into~\eqref{eq:full_quad_ub} gives $R_{N,N-1}(\kappa)\le\frac{(N-1)(N-2)}{6}(\bar\kappa-\kappa_H)$; dividing by $\operatorname{EISL}_{N-1,\kappa}(V)=\frac{N-1}{6}[3N-(2N-1)\bar\kappa]$ proves~\eqref{eq:full_eisl_closed}.

\emph{Proof of~\eqref{eq:uniform_prefix}.}
Dropping $L_K^{\mathrm{out}}(h^-)\ge 0$ in~\eqref{app:eq:prefix-quadratic} leaves $Nd^TB_{N,K}d=C_{N,K}(h^-)\ge u^2+\sum_{k=1}^K(K-k)(h_k^-)^2$ with $u:=\sum_{k=1}^Kh_k^-$.

\emph{Case 1 ($K\le N/2$):} To absorb $h_K^-$ (whose weight $K-k$ vanishes in $C_{N,K}(h^-)$) into $u$, writing $\frac{N-m}{N}=\frac{N-K}{N}+\frac{K-m}{N}$ in~\eqref{app:eq:w_by_parts} yields
\begin{equation*}
 -(w^\circ)^Td=\frac{2(N-K)}{N}u+\frac{2}{N}\sum_{m=1}^{K-1}(K-m)h_m^-.
\end{equation*}
Writing $(K-m)h_m^-=\sqrt{K-m}\,(\sqrt{K-m}\,h_m^-)$ and applying Cauchy--Schwarz against $Nd^TB_{N,K}d\ge u^2+\sum_{m=1}^{K-1}(K-m)(h_m^-)^2$ gives
\begin{align*}
 \frac{(w^\circ)^TB_{N,K}^\dagger w^\circ}{N}
 &\le\frac{4(N-K)^2}{N^2}+\frac{4}{N^2}\sum_{m=1}^{K-1}(K-m)\\
 &=4-\frac{8K}{N}+\frac{6K^2-2K}{N^2}<4,
\end{align*}
since $6K\le 3N<8N$.

\emph{Case 2 ($K>N/2$):} Set $s=N-K-1\ge 0$ and $m_1=2K-N\ge 1$. Antisymmetry cancels paired indices $N-K\le k\le K$ inside $u$, leaving $u=\sum_{m=1}^sh_m^-$, while combining $(K-m)+(K-(N-m))=m_1$ gives $Nd^TB_{N,K}d\ge u^2+\sum_{m=1}^s(K-m)(h_m^-)^2+m_1\sum_{m=N-K}^{m_0}(h_m^-)^2$. Writing $\frac{N-m}{N}=\frac{N-K}{N}+\frac{K-m}{N}$ for $1\le m\le s$ in~\eqref{app:eq:w_by_parts} gives
\begin{align*}
 -(w^\circ)^Td={}&\frac{2(N-K)}{N}u+\frac{2}{N}\sum_{m=1}^s(K-m)h_m^-\\
 &+\frac{2}{N}\sum_{m=N-K}^{m_0}(N-2m)h_m^-.
\end{align*}
Applying Cauchy--Schwarz across these three disjoint sets of terms against the weighted lower bound on $Nd^TB_{N,K}d$ and using $\sum_{m=N-K}^{m_0}(N-2m)^2=\frac{m_1(m_1+1)(m_1+2)}{6}$ gives
\begin{align*}
 N^{-1}(w^\circ)^TB_{N,K}^\dagger w^\circ
 &\le\frac{4(N-K)^2}{N^2}+\frac{4}{N^2}\sum_{m=1}^s(K-m)\\
 &\quad +\frac{4}{m_1N^2}\sum_{m=N-K}^{m_0}(N-2m)^2\\
 &=\frac{4(N-K)^2+2s(3K-N)}{N^2}\\
 &\quad +\frac{2(m_1+1)(m_1+2)}{3N^2}<1+2+\frac23<4,
\end{align*}
since $N-K<N/2$, $s<N/2$, $3K-N<2N$, and $m_1\le N-2$. Thus $(w^\circ)^TB_{N,K}^\dagger w^\circ<4N$, so~\eqref{eq:full_quad_ub} yields $R_{N,K}(\kappa)<N^2(\bar\kappa-\kappa_H)$. Finally, since nonconstant $\kappa\in(0,1]^N$ satisfies $\bar\kappa<1$ and $K+1\le N$,
\begin{align*}
 \operatorname{EISL}_{K,\kappa}(V)
 &=\sum_{k=1}^K(N-k)\Bigl(1-\frac{N-k}{N}\bar\kappa\Bigr)\\
 &>(1-\bar\kappa)K\Bigl(N-\frac{K+1}{2}\Bigr)
 \ge\frac{1-\bar\kappa}{2}NK,
\end{align*}
proving~\eqref{eq:uniform_prefix}.
\end{proof}

\section{Optimization Methodology and Perturbation-Scaling Verification}
\label{supp:numerics}

\begin{figure*}[t]
\centering
\begin{minipage}[t]{0.42\textwidth}
\centering
{\footnotesize (a) Small-mismatch scaling}\\[2pt]
\includegraphics[width=\textwidth]{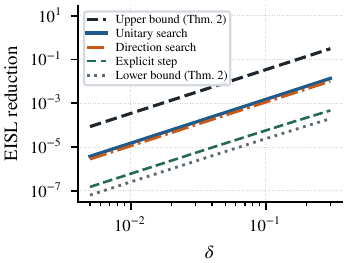}
\end{minipage}\hspace{0.05\textwidth}%
\begin{minipage}[t]{0.42\textwidth}
\centering
{\footnotesize (b) Entrywise power scaling}\\[2pt]
\includegraphics[width=\textwidth]{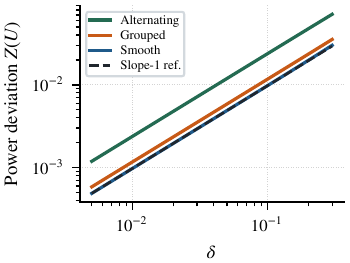}
\end{minipage}
\caption{Controlled small-mismatch perturbation scaling for $N=12$, $K=4$, and $\kappa=0.8\,\mathbf1+\delta g$. (a) Factorized upper bound~\eqref{eq:full_quad_ub}, lower bound~\eqref{eq:loss_bounds}, and attained gains (explicit step $U_{\mathrm{corr}}$, 1-D geodesic/direction search, and full unitary search) along $g_{\mathrm{smooth}}$, confirming $\Theta(\delta^2)$ scaling. (b) Entrywise power deviation $Z(U)=\|P(U)-\mathbf1\mathbf1^T/N\|_F$ of the converged unitary-search basis across alternating, grouped, and smooth mismatch profiles, confirming linear slope-$1$ scaling (dashed reference line).}
\label{fig:supp-scaling}
\end{figure*}

\begin{table*}[t]
\centering
\caption{Summary of Numerical Benchmarks Supporting Section~\ref{sec:numerics} of the Main Paper}
\label{tab:supp-benchmarks}
\renewcommand{\arraystretch}{1.15}
\begin{tabularx}{\textwidth}{@{} >{\raggedright\arraybackslash}p{1.20in} >{\raggedright\arraybackslash}p{1.45in} >{\raggedright\arraybackslash}X >{\raggedright\arraybackslash}X @{}}
\toprule
Benchmark & Block Length \& Weights & Constellation / Kurtosis Profile & Optimization \& Upper-Bound Evaluation \\
\midrule
Perturbation scaling (Fig.~\ref{fig:supp-scaling}) &
$N=12$, prefix $K=4$ &
$\kappa=0.8\,\mathbf1+\delta g$, $15$ log-spaced $\delta\in[0.005,0.3]$; $g\in\{g_{\mathrm{smooth}},g_{\mathrm{grp}},g_{\mathrm{alt}}\}$ &
Explicit step $U_{\mathrm{corr}}$, 1-D geodesic search, and Riemannian conjugate-gradient (CG) ascent from fixed Fourier assignment; bounds~\eqref{eq:full_quad_ub}--\eqref{eq:loss_bounds} \\
Non-prefix transition (Fig.~\ref{fig:alpha-transition}) &
$N=16$, $a_k=k^\alpha$, $\alpha\in\{0,0.1,\ldots,1\}$ &
Equal-count QPSK/64-QAM &
20-start Riemannian CG ($\alpha<1$; $\alpha=1$ exact by Theorem~\ref{thm:classification}); full-$B$~\eqref{eq:full_quad_ub} and dual-certified DS-QP~\eqref{eq:ds_qp} \\
Dimension sweep (Fig.~\ref{fig:sweep}) &
$N\in\{8,16,32,64\}$, $K\in\{1,N/4,N-1\}$ &
Equal-count QPSK/16-, QPSK/64-QAM; near-equal 16/64/256-QAM$^\dagger$ &
20-start Riemannian CG; analytical bounds~\eqref{eq:lag1_closed}, \eqref{eq:full_quad_ub}, \eqref{eq:full_eisl_closed} and dual-certified DS-QP~\eqref{eq:ds_qp} \\
Sidelobe spillover (Fig.~\ref{fig:lag-tradeoff}, Sec.~\ref{sec:numerics}-C) &
Localized prefixes $K\in\{1,N/4\}$ of Fig.~\ref{fig:sweep} &
Same three uniform mixtures as Fig.~\ref{fig:sweep} &
Best 20-start prefix-optimized basis $\widehat U$; out-of-window rise $\eta_{\mathrm{out}}(\widehat U)$ in~\eqref{eq:spillover-metric} \\
\bottomrule
\end{tabularx}
\vspace{2pt}
\par\noindent\begin{minipage}{\textwidth}\footnotesize
$^\dagger$For 16/64/256-QAM, the remainder $N\bmod 3$ is assigned in order to 16-QAM and 64-QAM so symbol counts differ by at most one.
\end{minipage}
\end{table*}

\subsection{Riemannian Optimization on \texorpdfstring{$\mathcal U(N)$}{U(N)}}

For the deterministic score $J=J_{a,\kappa}$ in~\eqref{eq:eisl}, the Euclidean directional derivative along $E\in\mathbb C^{N\times N}$ is $dJ(U)[E]=2\operatorname{Re}\tr(G^HE)$, where column $j$ of the Euclidean gradient $G\in\mathbb C^{N\times N}$ is
\begin{equation}
G_{:,j}=\kappa_j\sum_{k=1}^{N-1} a_k\bigl(
\overline{r_k(u_j)}J_ku_j+r_k(u_j)J_k^{H}u_j\bigr).
\label{eq:numerical-gradient}
\end{equation}
Equip the tangent space $T_U\mathcal U(N)=\{HU:H\in\mathfrak u(N)\}$ (where $\mathfrak u(N)=\{H\in\mathbb C^{N\times N}:H^H=-H\}$ is the space of skew-Hermitian matrices) with the Frobenius inner product $\langle H_1U,H_2U\rangle_U=\operatorname{Re}\tr(H_1^HH_2)$. Representing tangent vectors by their skew-Hermitian factors $H\in\mathfrak u(N)$ identifies the Riemannian gradient with $Y=GU^H-UG^H\in\mathfrak u(N)$. For every $H\in\mathfrak u(N)$, $\operatorname{Re}\tr(Y^HH)=2\operatorname{Re}\tr(G^HHU)=dJ(U)[HU]$, so $\frac{d}{dt}J(e^{tY}U)|_{t=0}=\|Y\|_F^2$. Stationarity is monitored through the normalized gradient residual
\begin{equation}
\rho(U)=\frac{\|Y\|_F}{\max\{1,|J_{a,\kappa}(U)|\}}.
\label{eq:numerical-residual}
\end{equation}

Because every tangent vector at $U$ is represented by a skew-Hermitian matrix in $\mathfrak u(N)$, consecutive gradients and search directions combine directly in $\mathfrak u(N)$ under Riemannian Polak--Ribi\`ere-plus conjugate-gradient (CG) ascent~\begin{NoHyper}\cite{ref26}\end{NoHyper}. Each iteration advances along the matrix-exponential geodesic step $U\mapsto e^{tD}U$ ($D\in\mathfrak u(N)$) via backtracking Armijo line search, with periodic gradient restarts and polar projection onto $\mathcal U(N)$ to suppress numerical drift. Along the commutator geodesic $e^{tX}V$ of Theorem~\ref{thm:quadratic}, 1-D geodesic (direction) search maximizes $t\mapsto J_{a,\kappa}(e^{tX}V)$ initialized from the guaranteed-ascent step $t=1/L_a$. All unitary-search trajectories terminate once $\rho(U)\le 10^{-6}$, with unitarity maintained to $\|U^HU-I_N\|_F<10^{-12}$.

Since $J_{a,\Pi\kappa}(U\Pi^T)=J_{a,\kappa}(U)$ for any permutation matrix $\Pi$, the global gap $R_a(\kappa)$ depends only on the multiset of $\kappa_j$, whereas the local optimum reached from a fixed Fourier basis depends on how symbol classes are assigned across DFT frequencies. Each multi-start benchmark in Figs.~\ref{fig:alpha-transition} and~\ref{fig:sweep} therefore evaluates $20$ initializations:
\begin{enumerate}
\item \emph{Ten Fourier-seeded starts:} one contiguous grouped ordering, one cyclically interleaved ordering, and eight independent random permutations of $\kappa$, each initialized at its 1-D geodesic maximum along $e^{tX}V$.
\item \emph{Ten independent Haar-random starts:} unitary matrices drawn uniformly (with respect to the Haar measure) on $\mathcal U(N)$ via QR factorization of i.i.d.\ standard complex Gaussian matrices with positive real diagonal entries in $R$, at a fixed grouped $\kappa$.
\end{enumerate}
Consistent with the entrywise power stability in Theorem~\ref{thm:quadratic}, bases matching or outperforming OFDM stay close to uniform entrywise power, so Fourier-seeded starts reliably reach the best local optima. Across all tested benchmarks, Haar-random starts exceed Fourier-seeded starts only in the three $N=8$ 16/64/256-QAM settings, by at most $0.003$ percentage points.

\subsection{Dual-Certified Evaluation of the Doubly Stochastic Bound}

Primal iterates $\widetilde P\in\mathcal T$ for the concave DS-QP~\eqref{eq:ds_qp} are computed via accelerated projected gradient ascent with adaptive restart. For the equal-count two-class reduction~\eqref{eq:ds_two_group}, each step uses exact Euclidean projection onto $\{z\in\mathbb R^N:\mathbf1^Tz=0,\,|z_i|\le 1/N\}$. For $M\ge 3$, each step uses Dykstra's alternating projection onto the nonnegative row-sum and column-sum constraints of $\mathcal T$.

To obtain a rigorous upper bound immune to solver tolerance, let $C=\nabla F(\widetilde P)$ at any primal iterate $\widetilde P\in\mathcal T$. Concavity of $F$ gives $U_a^{\mathrm{DS}}(\kappa)\le F(\widetilde P)-\langle C,\widetilde P\rangle+\max_{\widetilde Q\in\mathcal T}\langle C,\widetilde Q\rangle$. Passing to the dual of the linear program $\max_{\widetilde Q\in\mathcal T}\langle C,\widetilde Q\rangle$ and eliminating $\phi_i$ explicitly yields
\begin{align}
&\max_{\widetilde Q\in\mathcal T}\langle C,\widetilde Q\rangle
=\min_{\phi_i+\psi_g\ge C_{ig}}\Biggl(
\sum_{i=0}^{N-1}\phi_i+\sum_{g=1}^M n_g\psi_g\Biggr)\notag\\
&\quad=\min_{\psi\in\mathbb R^M}\Biggl[
\sum_{i=0}^{N-1}\max_{g}(C_{ig}-\psi_g)+\sum_{g=1}^M n_g\psi_g\Biggr],
\label{eq:dual-lp}
\end{align}
which recovers the dual certificate~\eqref{eq:dual_cert} with $\phi_i=\max_{1\le g\le M}(C_{ig}-\psi_g)$. By translation invariance $\psi\mapsto\psi+c\mathbf1_M$ (since $\sum_{g=1}^M n_g=N$), we fix $\psi_1=0$. For any two-class mixture ($M=2$), let $\Delta_i=C_{i,2}-C_{i,1}$ with order statistics $\Delta_{(1)}\le\cdots\le\Delta_{(N)}$. The piecewise-linear convex objective in~\eqref{eq:dual-lp} is minimized on $[\Delta_{(n_1)},\Delta_{(n_1+1)}]$, which for equal counts ($n_1=n_2=N/2$) admits the closed-form choice $\psi_2=\operatorname{median}(C_{:,2}-C_{:,1})$. For $M\ge 3$, optimal dual multipliers $\psi$ are obtained directly from the linear program~\eqref{eq:dual-lp}. Because~\eqref{eq:dual_cert} holds for every pair $(\widetilde P,\psi)$, every reported bound is mathematically certified. Across all benchmarks in Figs.~\ref{fig:alpha-transition} and~\ref{fig:sweep}, the duality gap between~\eqref{eq:dual_cert} and the feasible primal value $F(\widetilde P)$ is nonnegative and below $10^{-11}$, with primal feasibility residual below $10^{-13}$.

\subsection{Perturbation-Scaling Study and Sidelobe Spillover Metric}

To verify both the quadratic loss scaling and linear power stability of Theorem~\ref{thm:quadratic} while probing the spectral dependence of local ascent, Fig.~\ref{fig:supp-scaling} sets $N=12$, $K=4$, and $\kappa=0.8\,\mathbf{1}+\delta g$ over $15$ logarithmically spaced amplitudes $\delta\in[0.005,0.3]$ (within the $[13/21,1]$ range spanned by 64-QAM and QPSK, realizable via subcarrier-dependent probabilistic shaping). Three zero-mean, unit-norm profiles ($\mathbf1^Tg=0$, $\|g\|_2=1$) span distinct DFT frequency structures:
\begin{itemize}
\item \emph{Smooth ($g_{\mathrm{smooth}}$):} low-frequency harmonic profile $\widetilde g_{i+1}=\cos(2\pi i/N)+0.3\sin(4\pi i/N)$ ($i=0,\ldots,N-1$), normalized as $g_{\mathrm{smooth}}=\widetilde g/\|\widetilde g\|_2$.
\item \emph{Grouped ($g_{\mathrm{grp}}$):} two-block step taking $+1/\sqrt N$ on the first $N/2$ symbols and $-1/\sqrt N$ on the remaining $N/2$ symbols.
\item \emph{Alternating ($g_{\mathrm{alt}}$):} Nyquist-frequency oscillation $[g_{\mathrm{alt}}]_{i+1}=(-1)^i/\sqrt N$ ($i=0,\ldots,N-1$).
\end{itemize}
Because $g_{\mathrm{grp}}$ and $g_{\mathrm{alt}}$ are permutations of the same vector, they share identical global optimality loss $R_{12,4}(\kappa)$ and analytical upper bounds. Their distinct DFT spectra $c_m$ in~\eqref{eq:moment_fourier}, however, yield different initial commutator norms $\Gamma$ and converged local solutions from the fixed Fourier assignment, explaining the vertical offset in Fig.~\ref{fig:supp-scaling}(b). In the small-mismatch regime, Fig.~\ref{fig:supp-scaling}(a) confirms that $U_{\mathrm{corr}}$, 1-D geodesic search, and full unitary search all track the predicted $\Theta(\delta^2)$ scaling between~\eqref{eq:loss_bounds} and~\eqref{eq:full_quad_ub}. Correspondingly, Fig.~\ref{fig:supp-scaling}(b) confirms linear slope-$1$ scaling of $Z(U)=\|P(U)-\mathbf1\mathbf1^T/N\|_F$ across all three profiles.

Finally, for the localized-prefix benchmarks ($K\in\{1,N/4\}$) in Section~\ref{sec:numerics}-C, let $\widehat U$ denote the best 20-start prefix-optimized basis and $\operatorname{ESL}_k(U)=(N-k)-\sum_{j=1}^N\kappa_j|r_k(u_j)|^2$ the expected lag-$k$ sidelobe level. Out-of-window sidelobe inflation relative to OFDM is quantified by
\begin{equation}
\eta_{\mathrm{out}}(\widehat U)
:=100\,\frac{\sum_{k=K+1}^{N-1}\bigl[\operatorname{ESL}_k(\widehat U)-\operatorname{ESL}_k(V)\bigr]}
{\sum_{k=K+1}^{N-1}\operatorname{ESL}_k(V)}.
\label{eq:spillover-metric}
\end{equation}
Across all $24$ localized settings summarized in Table~\ref{tab:supp-benchmarks}, $\eta_{\mathrm{out}}(\widehat U)$ is strictly positive, peaking at $+2.13\%$ for $K=N/4$ ($N=64$, QPSK/64-QAM) and $+18.23\%$ for $K=1$ ($N=64$, QPSK/16-QAM). This out-of-window rise outweighs the in-window gain and increases unweighted full-lag EISL ($K=N-1$) in every case.

\label{main:lastpage}

\begin{thebibliography}{26}
\interlinepenalty=10000
\bibitem{ref1}
C.~Sturm and W.~Wiesbeck, ``Waveform design and signal processing aspects for fusion of wireless communications and radar sensing,'' \emph{Proc. IEEE}, vol.~99, no.~7, pp.~1236--1259, 2011.

\bibitem{ref2}
F.~Liu, Y.~Cui, C.~Masouros, J.~Xu, T.~X.~Han, Y.~C.~Eldar, and S.~Buzzi, ``Integrated sensing and communications: Toward dual-functional wireless networks for 6G and beyond,'' \emph{IEEE J. Sel. Areas Commun.}, vol.~40, no.~6, pp.~1728--1767, 2022.

\bibitem{ref3}
F.~Liu, Y.-F.~Liu, Y.~Cui, C.~Masouros, J.~Xu, T.~X.~Han, S.~Buzzi, Y.~C.~Eldar, and S.~Jin, ``Sensing with communication signals: From information theory to signal processing,'' \emph{IEEE J. Sel. Areas Commun.}, vol.~44, pp.~1--30, 2026.

\bibitem{ref8}
F.~Liu, Y.~Zhang, Y.~Xiong, S.~Li, W.~Yuan, F.~Gao, S.~Jin, and G.~Caire, ``CP-OFDM achieves the lowest average ranging sidelobe under QAM/PSK constellations,'' \emph{IEEE Trans. Inf. Theory}, vol.~71, no.~9, pp.~6950--6967, 2025.

\bibitem{ref20}
Y.~Xiong, F.~Liu, Y.~Cui, W.~Yuan, T.~X.~Han, and G.~Caire, ``On the fundamental tradeoff of integrated sensing and communications under Gaussian channels,'' \emph{IEEE Trans. Inf. Theory}, vol.~69, no.~9, pp.~5723--5751, 2023.

\bibitem{ref10}
Y.~Xiong, F.~Liu, Y.-F.~Liu, S.~Jin, and J.~Zhang, ``On the optimality of OFDM for aperiodic ranging,'' arXiv:2610.02843, Oct.~2026. [Online]. Available: \url{https://arxiv.org/abs/2610.02843}

\bibitem{ref9}
F.~Liu, Y.~Xiong, S.~Lu, S.~Li, W.~Yuan, C.~Masouros, S.~Jin, and G.~Caire, ``Uncovering the iceberg in the sea: Fundamentals of pulse shaping and modulation design for random ISAC signals,'' \emph{IEEE Trans. Signal Process.}, vol.~73, pp.~2511--2526, 2025.

\bibitem{ref4}
P.~S.~Chow, J.~M.~Cioffi, and J.~A.~C.~Bingham, ``A practical discrete multitone transceiver loading algorithm for data transmission over spectrally shaped channels,'' \emph{IEEE Trans. Commun.}, vol.~43, no.~2/3/4, pp.~773--775, 1995.

\bibitem{ref5}
ITU-T, ``Asymmetric digital subscriber line (ADSL) \mbox{transceivers},'' International Telecommunication Union, Recommendation G.992.1, 1999, secs.~7.8.4 and~7.9.1. [Online]. Available: \url{https://www.itu.int/rec/T-REC-G.992.1-199907-I}

\bibitem{ref6}
K.~Meng, K.~Han, C.~Masouros, and F.~Liu, ``Constellation selection and power control for OFDM-based ISAC: From theory to prototype,'' \emph{IEEE Trans. Signal Process.}, early access, 2026.

\bibitem{ref7}
Z.~Du, F.~Liu, Y.~Xiong, T.~X.~Han, Y.~C.~Eldar, and S.~Jin, ``Reshaping the ISAC tradeoff under OFDM signaling: A probabilistic constellation shaping approach,'' \emph{IEEE Trans. Signal Process.}, vol.~72, pp.~4782--4797, 2024.

\bibitem{ref11}
Y.~Zhang, S.~Aditya, and B.~Clerckx, ``Input distribution optimization in OFDM dual-function radar-communication systems,'' \emph{IEEE Trans. Signal Process.}, vol.~72, pp.~5258--5273, 2024.

\bibitem{ref12}
Y.~Zhang, F.~Liu, T.~Liu, and S.~Jin, ``Optimal power allocation for OFDM-based ranging using random communication signals,'' \emph{IEEE Trans. Wireless Commun.}, vol.~25, pp.~6460--6473, 2026.

\bibitem{ref23}
P.~Li, M.~Li, R.~Liu, Q.~Liu, and A.~L.~Swindlehurst, ``Sensing-oriented adaptive resource allocation designs for OFDM-ISAC systems,'' \emph{IEEE Trans. Signal Process.}, vol.~73, pp.~5121--5135, 2025.

\bibitem{ref13}
J.~Song, P.~Babu, and D.~P.~Palomar, ``Optimization methods for designing sequences with low autocorrelation sidelobes,'' \emph{IEEE Trans. Signal Process.}, vol.~63, no.~15, pp.~3998--4009, 2015.

\bibitem{ref14}
J.~Song, P.~Babu, and D.~P.~Palomar, ``Sequence design to minimize the weighted integrated and peak sidelobe levels,'' \emph{IEEE Trans. Signal Process.}, vol.~64, no.~8, pp.~2051--2064, 2016.

\bibitem{ref15}
S.~Lu, F.~Liu, F.~Dong, Y.~Xiong, J.~Xu, Y.-F.~Liu, and S.~Jin, ``Random ISAC signals deserve dedicated precoding,'' \emph{IEEE Trans. Signal Process.}, vol.~72, pp.~3453--3469, 2024.

\bibitem{ref16}
P.~Li, M.~Li, R.~Liu, Q.~Liu, and A.~L.~Swindlehurst, ``MIMO-OFDM ISAC waveform design for range-Doppler sidelobe suppression,'' \emph{IEEE Trans. Wireless Commun.}, vol.~24, no.~2, pp.~1001--1015, 2025.

\bibitem{ref17}
H.~Pu, H.~Li, Z.~Han, and H.~V.~Poor, ``Trellis waveform shaping for sidelobe reduction in integrated sensing and communications: A duality with PAPR mitigation,'' \emph{IEEE Trans. Commun.}, vol.~74, pp.~5473--5488, 2026.

\bibitem{ref18}
Z.~Liao, F.~Liu, S.~Li, Y.~Xiong, W.~Yuan, C.~Masouros, and M.~Lops, ``Pulse shaping for random ISAC signals: The ambiguity function between symbols matters,'' \emph{IEEE Trans. Wireless Commun.}, vol.~24, no.~4, pp.~2832--2846, 2025.

\bibitem{ref19}
J.~Shi, Y.~Xiong, Z.~Jing, J.~Wu, and F.~Liu, ``CE-OFDM with phase rotation and pulse shaping for power-constrained ISAC,'' \emph{IEEE Trans. Commun.}, vol.~74, pp.~14086--14102, 2026.

\bibitem{ref22}
C.~Luo, L.~Xiang, and K.~Yang, ``Shaping delay-Doppler ambiguity in practical OFDM-ISAC,'' arXiv:2609.10300, Sept.~2026. [Online]. Available: \url{https://arxiv.org/abs/2609.10300}

\bibitem{ref21}
Y.~Zhang, F.~Liu, Y.~Xiong, W.~Yuan, S.~Li, L.~Zheng, T.~X.~Han, C.~Masouros, and S.~Jin, ``On discrete ambiguity functions of random communication waveforms,'' arXiv:2512.08352, Feb.~2026. [Online]. Available: \url{https://arxiv.org/abs/2512.08352}

\bibitem{ref24}
D.~Yang, K.~Meng, C.~Masouros, and K.~Han, ``Constellation-independent range estimation in payload-based OFDM-ISAC,'' \emph{IEEE Wireless Commun. Lett.}, early access, 2026.

\bibitem{ref25}
F.~R.~K.~Chung, \emph{Spectral Graph Theory}, ser.~CBMS Regional Conference Series in Mathematics. Providence, RI, USA: American Mathematical Society, 1997, vol.~92.

\bibitem{ref26}
A.~Edelman, T.~A.~Arias, and S.~T.~Smith, ``The geometry of algorithms with orthogonality constraints,'' \emph{SIAM J. Matrix Anal. Appl.}, vol.~20, no.~2, pp.~303--353, 1998.
\end{thebibliography}
\end{document}